\documentclass[11pt]{article}

\usepackage{amsmath,amssymb,amsfonts}%
\usepackage{amsthm}%
\usepackage{mathrsfs}%
\usepackage[title]{appendix}%
\usepackage{xcolor}%
\usepackage{textcomp}%
\usepackage{manyfoot}%
\usepackage{booktabs}%
\usepackage{algorithm}%
\usepackage{algorithmicx}%
\usepackage{algpseudocode}%
\usepackage{listings}%
\usepackage{placeins}%

\usepackage[margin=1in]{geometry}

\usepackage{graphicx}
\usepackage{hyperref}

\usepackage{enumitem}

\usepackage{parskip}
\usepackage{stmaryrd}
\usepackage{multirow}

\theoremstyle{thmstyleone}%
\newtheorem{lemma}{Lemma}
\newtheorem{property}{Property}

\theoremstyle{thmstyletwo}%
\newtheorem{example}{Example}%
\newtheorem{remark}{Remark}%

\theoremstyle{thmstylethree}%
\newtheorem{definition}{Definition}%

\algrenewcommand\algorithmicrequire{\textbf{Input:}}
\algrenewcommand\algorithmicensure{\textbf{Output:}}

\newcommand{\semantics}[1]{\llbracket #1 \rrbracket}

\usepackage{setspace}
\usepackage{fancyhdr}
\fancypagestyle{specialheader}{
  \fancyhf{} 
  \fancyhead[C]{\copyright{} 2026. California Institute of Technology. Government sponsorship acknowledged.} 
}

\title{Formal Assurance Case Semantics}

\author{Alessandro Pinto \\ {apinto@jpl.nasa.gov} \\
NASA Jet Propulsion Laboratory, California Institute of Technology \\
4800 Oak Grove Drive, Pasadena, CA 91109}

\begin{document}

\maketitle
\thispagestyle{specialheader}

\begin{abstract}
Assurance cases are used across safety- and security-critical industries, and a range of standard notations have been developed to express them. 
However, these notations are documentation-oriented, for they are designed to communicate an argument to a human reviewer. Thus, notation standards strive to support a wide range of dialectic primitives and patterns, while leaving room for interpretation which can rely on the intuition and judgement of human experts. 
Efforts to give assurance cases a formal footing have proliferated, but they agree neither on notation nor on semantics, and propose specialized automatic analysis processes that don't generalize. 

We address this fragmentation by defining a common semantic domain for assurance cases: a minimal, notation-independent graphical model with precise semantics. This normal model is not meant to be used by reviewers, but rather by machines for automated analysis. Humans can still use a standard notation which can then be compiled into the normal model: a process that also forces tool developers to give a precise meaning to the standard notation. 

Over the normal model we define three semantics: support, propositional, and quantitative, and two Baconian analysis method that build on the support and propositional semantics. We provide algorithms for semantic and quantitative analysis. We show how common argumentation patterns, including defeaters and direct claim-to-claim relations, can be normalized onto the proposed model. Finally, we provide extensive validation results on synthetic and publicly available test cases. 
\end{abstract}

\section{Introduction}
\label{sec:introduction}

Assurance cases are structured arguments that a system possesses a critical property, such as safety, security, reliability, or regulatory compliance, justified by an explicit body of evidence. They are used across a broad range of safety- and security-critical industries, and their use continues to widen. For example, the recent UL 4600 standard recommends the development of a safety case for autonomous driving systems \cite{koopman2022ul4600}.

To make such arguments precise enough to be reviewed and reused, the community has developed standard notations and meta-models. The Goal Structuring Notation (GSN)\cite{GSNCommunityStandard2021} and the Claims-Arguments-Evidence (CAE) notation\cite{adelard1998ascad} provide graphical vocabularies for argument structures. The Object Management Group's Structured Assurance Case Meta-model (SACM)\cite{omgsacm2.2,heatonStructuredAssuranceCase} also provides an interchange meta-model for tools.

These standards were designed, above all, to \emph{communicate} an argument to a human reviewer. As a result, they are documentation-oriented, offering a rich and flexible set of notations that accommodate many styles of argumentation and favor human comprehension, but also leaving room for  interpretation. This informality becomes a limitation as soon as one wants to move beyond documentation toward the \emph{automated} construction and analysis of assurance cases. Recognizing this limitation, several previous efforts has sought to give assurance cases a formal underpinning. Assurance 2.0 emphasizes the definition of validity and soundness of the argumentation process and the systematic treatment of defeaters\cite{bloomfieldAssessingConfidenceAssurance,rushbyInterpretationEvaluationAssurance,varadarajanCLARISSAFoundationsTools2023,varadarajanEnablingTheoryBasedContinuous2024}, with automated semantic analysis supported by goal-directed answer-set programming\cite{murugesanSemanticAnalysisAssurance,murugesanAutomatingSemanticAnalysis2024}. Other lines of work formalize the argument language itself as a functional program\cite{matsunoDesignImplementationAssurance2014}, embed cases in an interactive theorem prover so that formal and informal evidence can be combined under machine-checked guarantees\cite{fosterFormalModelBasedAssurance2020,fosterIntegrationFormalProof2021}, integrate constraint solvers and large language models to reason about trustworthiness derivation trees\cite{chenTrustaReasoningAssurance2023}, or attach quantitative confidence to arguments using Dempster--Shafer theory \cite{wangSafetyCaseConfidence2019}. In our own earlier work we treated assurance-case construction as a synthesis problem over hierarchical contract nets\cite{10.1007/978-3-031-06773-0_9}.

These proposals, however, don't yet paint a uniform and unambiguous interpretation of assurance cases. Each tends to fix a particular notation and commit to a single interpretation. It is not clear how these interpretations relate to each other.

Our aim is therefore twofold. First, we define a common \emph{structural domain} for assurance cases that is  minimal and that we call  \emph{normal model}. This model is simple, yet expressive enough to serve as a target into which the constructs of existing notations can be compiled.  Second, we provide several interpretations of an assurance case expressed in the normal model, and algorithms to determine whether  ``the argument holds'', and to what extent. More specifically, We proceed in four steps. First, we define a uniform notation-independent model of an assurance case as an annotated directed graph over claims, strategies, and base nodes, with support and attack edges (Section \ref{sec:model}). Second, over this single model we define a \emph{support}, a \emph{propositional}, a \emph{Baconian}, and a \emph{Dempster--Shafer} semantic interpretation and develop analysis algorithms for each (Sections \ref{sec:support-semantics}--\ref{sec:ds-semantics}). Third, we show how common argumentation patterns can be \emph{normalized} onto the model, so that the idioms of richer notations reduce to it (Section \ref{sec:normalization}). Fourth, we show the relation between the different interpretations (Section \ref{sec:semantic-relations}).

Once assurance cases are normalized, the relation among the different interpretations can be formalized. The \emph{support} semantics is the most basic: it ignores the truth of the claims and asks only whether a node is \emph{supported by a complete argument} built from the leaves upward. The \emph{propositional} semantics, instead, is concerned with the truth of the claims. It treats each strategy as a logical implication and each node as a proposition. Under this interpretation,  a claim is supported if it is \emph{logically entailed }by the assurance case (true under every assignment consistent with the argument). We show that the support semantics defines a truth assignment which is one specific assignment in the propositional semantics. The \emph{Baconian} semantics grades an argument not by a number but by \emph{counting defeaters}---how many remain active versus how many have been addressed. We show that claims that are supported by an argument according to the support or propositional semantics have no active attackers in the Baconian semantics. The \emph{Dempster--Shafer} semantics is \emph{quantitative}: each node is associated with probability masses for its support, counter-support, and ignorance, and propagates these through the graph to yield graded belief and plausibility. We show that when the source node in the normal model are either certainly true or certainly false, the Dempster--Shafer analysis maps to the support semantics.

\section{Assurance Case Model}
\label{sec:model}

The structure of an assurance case is represented by an annotated directed graph. This minimal mathematical model captures the essential structure needed for automated construction and analysis while remaining compatible with standard notations such as GSN, CAE, and SACM.

\begin{definition}[Assurance Case Graph]
An assurance case graph is a directed graph $G = (V, E, \tau, \lambda)$ where:

\begin{itemize}
\item $V$ is a finite set of nodes
\item $E \subseteq V \times V$ is the set of directed edges
\item $\tau: V \to \mathcal{T}_V$ maps a node to a type. The allowed node types are $\mathit{claim}$, $\mathit{strategy}$, $\mathit{evidence}$, $\mathit{fact}$, and $\mathit{assumption}$. Nodes of types $\mathit{evidence}$, $\mathit{fact}$, and $\mathit{assumption}$ are collectively referred to as \emph{base nodes}.
\item $\lambda: E \to \{\mathit{support}, \mathit{attack}\}$ maps an edge to its type.
\end{itemize}
\end{definition}

This approach to the structural definition of an assurance case is similar in spirit to previous work \cite{denneyFormalBasisSafety2013} and \cite{bishopSHIPSafetyCase1995}. In common notations such as GSN, arrows point from a claim toward the sub-claims and evidence that decompose it, so that an edge follows the \emph{decomposition} of a goal. We adopt the opposite convention: an edge points from a node to a node it helps to support or attack, so that edges follow the direction in which evidence is \emph{aggregated} toward the top-level claims. Consequently, the top-level claims are the sinks of the graph, while its sources are the nodes that require no further support: facts, unchallenged evidence, unchallenged assumptions, and unsupported claims. Reading the graph from sources to sinks traces the argument from raw evidence to the conclusions it establishes.

We distinguish three essential categories of nodes. Claims are propositions to be established. A claim node without input edges is an \emph{unsupported claim} and is automatically considered defeasible. Otherwise, a claim is supported by one or more input edges that must originate from strategy nodes. Claims may have one or more output edges, which can only connect to strategies.

Strategies represent inference rules that deduce a conclusion from one or more premises. The premises of a strategy can be claims or base nodes. Strategies serve as the logical connectors in the argument structure, representing the reasoning steps that link base nodes to top-level claims.

The base nodes are of three types: evidence, facts, and assumptions. Facts represent propositions that have been established to be true and cannot be questioned, such as that the gravitational acceleration on Earth is equal to \(9.81 \ m/s^2\). Because they cannot be attacked by any doubt, and don't need any justification, facts are always source nodes. Evidence nodes represent data obtained through methods, processes and tools outside the assurance case. Assumptions are propositions that are accepted without proof and represent hypotheses or conditions that are taken to be true for the purpose of the argument. However, both evidence and assumptions can be challenged, and therefore they are not necessarily source nodes.

\begin{figure}[t]
\centering
\includegraphics[width=0.8\textwidth]{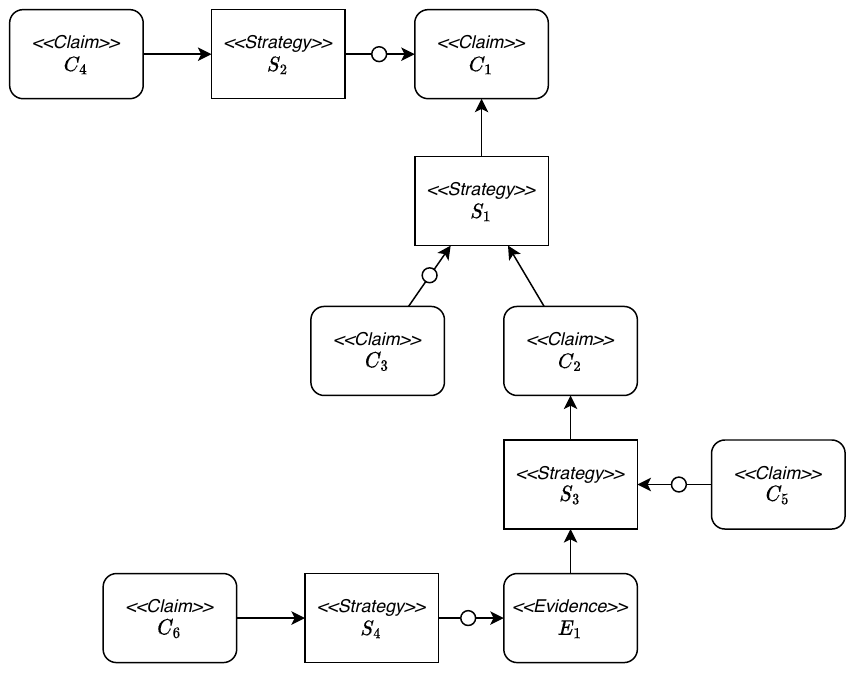}
\caption{Attack patterns in assurance cases.}
\label{fig:attack-patters}
\end{figure}

Figure \ref{fig:attack-patters} illustrates the notation and the attack patterns admitted by our model. Support edges are drawn as plain arrows; attack edges are annotated with a small white circle. Consider the top-level claim $C_1$. It is supported by strategy $S_1$, which in turn has a supporting claim $C_2$ and an attacking claim $C_3$. The attack edge from $C_3$ to $S_1$ expresses that, if $C_3$ holds, the conclusion of $S_1$ may fail to follow from its premises. The claim $C_1$ is also challenged directly by claim \(C_4\) via strategy $S_2$. A direct attack is not a doubt, but it rather argues that the attacked claim is false. Evidence $E_1$ is challenged in two distinct ways. Claim $C_5$ attacks the strategy that incorporates $E_1$, questioning whether $E_1$ is sufficient to support $C_2$. Claim $C_6$ attacks $E_1$ itself, questioning whether the processes, methods, and tools used to produce $E_1$ are adequate for what the evidence is meant to establish.

\begin{definition}[Predecessor and Successor Sets]
For a node $v \in V$:

\begin{align*}
\text{Pred}(v) &= \{u \in V \mid (u,v) \in E\} \quad \text{(predecessors)} \\
\text{Succ}(v) &= \{w \in V \mid (v,w) \in E\} \quad \text{(successors)} \\
\text{Supp}(v) &= \{u \in \text{Pred}(v) \mid \lambda(u,v) = \mathit{support}\} \quad \text{(supporting predecessors)} \\
\text{Att}(v) &= \{u \in \text{Pred}(v) \mid \lambda(u,v) = \mathit{attack}\} \quad \text{(attacking predecessors)}
\end{align*}
\end{definition}

\begin{definition}[Structurally Well-Formed Assurance Case]
\label{def:well-formed}
An assurance case graph $G = (V, E, \tau, \lambda)$ is \textbf{structurally well-formed} if it satisfies the following constraints:

\begin{enumerate}
\item \textbf{Facts have no predecessors:}
$$
\forall v \in V: \tau(v) = \mathit{fact} \Rightarrow \mathit{Pred}(v) = \emptyset
$$
\item \textbf{Evidence and assumptions have no supporting predecessors:}
$$
\forall v \in V : \tau(v) \in \{\text{evidence}, \text{assumption}\} \Rightarrow \text{Supp}(v) = \emptyset
$$
\item \textbf{Predecessors of claims, assumptions and evidence are strategies:}
$$
\forall v \in V : \tau(v) \in \{\text{claim},\text{assumption},\text{evidence}\} \Rightarrow \forall u \in \text{Pred}(v) : \tau(u) = \text{strategy}
$$
\item \textbf{Successors of claims, evidence, fact, and assumption are strategies:}
$$
\forall v \in V : \tau(v) \in \{\text{claim},\text{assumption},\text{evidence},\text{fact}\} \Rightarrow \forall u \in \text{Succ}(v) : \tau(u) = \text{strategy}
$$
\item \textbf{Successors of strategies are claims, evidence, or assumption:}
$$
\forall v \in V : \tau(v) = \text{strategy} \Rightarrow \forall u \in \text{Succ}(v) : \tau(u) \in \{\text{claim}, \text{evidence}, \text{assumption}\}
$$
\item \textbf{Graph is acyclic:} $G$ is a directed acyclic graph where the sink nodes are claims.
\end{enumerate}
\end{definition}

The constraints in Definition \ref{def:well-formed} enforce the layered structure that the rest of the paper relies on. Strategies are the only connectors, meaning that every edge into or out of a claim, and every edge into evidence or an assumption, passes through a strategy (constraints 3--5). In particular, evidence is never attached directly to a claim but only through a strategy, following the notion of \emph{evidence incorporation} of Assurance 2.0 \cite{bloomfieldAssessingConfidenceAssurance}. Constraints 1 and 2 fix which nodes may act as sources. A fact has no predecessors at all, while evidence and assumptions admit no supporting predecessors (i.e., they can be attacked but don't need to be supported by an argument). We call this minimal model the \emph{normal model}.

Notice that we do not introduce a dedicated defeater node type. A defeater is simply an ordinary sub-argument whose output (necessarily a strategy) is an attack edge rather than a support edge.  Because a defeater is itself an argument, it is itself defeasible, meaning that it can in turn be attacked by a counter-defeater, recursively, with no special machinery. To maintain structural rigor, our approach explicitly forbids symmetrical dogmatic conflicts, meaning that a claim cannot be challenged directly by another unproven assertion. A direct challenge to a claim is thus a strategy with an attack edge into it (the $S_2$/$C_4$ pattern in Figure \ref{fig:attack-patters}) which is interpreted as an argument for the claim's \emph{falsity} rather than a doubt.

Finally, acyclicity (constraint 6) guarantees that a well-formed graph admits a topological ordering from sources to sinks. All the algorithms that we develop leverage this property to guarantee termination.

\section{Support Semantics}
\label{sec:support-semantics}

We begin with the most basic interpretation of an assurance case. The support semantics asks only whether the argument \emph{supports} each node, but it is not concerned with the truth of the proposition denoted by a node. An assurance case is successful when its top-level claims are supported. As we will soon formally define, a strategy is supported when all of its supporting premises are supported and none of its attacking premises is supported. This is akin to \emph{negation as failure} \cite{murugesanSemanticAnalysisAssurance}.

Let $G=(V,E,\tau,\lambda)$ be a structurally well-formed assurance graph. A \emph{support valuation} is a binary classification function $\sigma : V \rightarrow \{\top,\bot\}$ that partitions the nodes into supported (the ones that map to $\top$) and unsupported (the ones that map to $\bot$). Support valuations must obey constraints that capture the intended semantics of the nodes. Let $v \in V$ be a generic node of the assurance graph. Facts are assumed to be true and therefore intrinsically supported by prior established knowledge, or scientific evidence. Thus, if \(\tau(v) = fact\), then:

\begin{equation}
\sigma(v) = \top.
\label{eq:supported-facts}
\end{equation}

A strategy can have supporting as well as attacking incoming edges. The strategy can be applied only if all supporting nodes are themselves supported, and none of the attacking node is supported. Thus, if \(\tau(v)=strategy\), then:

\begin{equation}
\sigma(v) \leftrightarrow 
\left(
\bigwedge_{u\in\operatorname{Supp}(v)}\sigma(u)
\right)
\land
\left(
\bigwedge_{u\in\operatorname{Att}(v)}\neg\sigma(u)
\right).
\label{eq:supportive-strategy}
\end{equation}

A strategy $s$ such that $\sigma(s)=\top$ is also called a \emph{supportive strategy}. An attacking predecessor acts as a disabling condition, namely a doubt that the conclusion can be derived from the premises. Notice that the semantics for attacking predecessors is disjunctive meaning that each of them is an independent reason for doubting that the proof is sufficient. We further use the convention that the disjunction over the empty set is $\bot$ and the conjunction is $\top$.

We can now define the constraints for evidence or assumption nodes. These nodes are supported by default unless they are attacked. Thus, if \(\tau(v) \in \{evidence, assumption\}\), then:

\begin{equation}
\sigma(v)
\leftrightarrow
\bigwedge_{s\in\operatorname{Att}(v)}
\neg\sigma(s) \qquad \textrm{or equivalently} \qquad \sigma(v)
\leftrightarrow
\neg
\left(
\bigvee_{s\in\operatorname{Att}(v)}\sigma(s)
\right).
\label{eq:base-support-status}
\end{equation}

Finally, we define the constraints for claims. Claims can  have a mix of supporting and attacking incoming edges. Recall that a direct attack to a claim $c$ is not a doubt, but rather an attempt at proving that the proposition represented by $c$ is actually false. On the other hand, a supportive strategy is a proof that such proposition is true. This means that there could be conflicts arising at a claim which is undesirable.

\begin{definition}[Semantically Ill-Formed Assurance Case]
A structurally well-formed assurance case graph $G=(V,E,\tau,\lambda)$ is \emph{semantically ill-formed} for the support semantics if there exists a claim $c\in V$ such that:

\begin{equation}
\left(
\bigvee_{s\in\operatorname{Supp}(c)}\sigma(s)
\right)
\land
\left(
\bigvee_{s'\in\operatorname{Att}(c)}\sigma(s')
\right) = \top.
\end{equation}

Otherwise, the assurance case is \emph{semantically well-formed}.
\end{definition}

Let $c$ be a claim in a semantically well-formed assurance case. The claim is supported if at least one supporting predecessor strategy is supportive while all attacking predecessor strategy are not. Thus, if \(\tau(v) = claim\), then:

\begin{equation}
\sigma(v)
\leftrightarrow
\left(
\bigvee_{s\in\operatorname{Supp}(v)}\sigma(s)
\right)
\land
\left(
\bigwedge_{s\in\operatorname{Att}(v)}\neg\sigma(s)
\right).
\label{eq:claim-support-status}
\end{equation}

Notice that a claim with no supporting predecessor strategy is unsupported, because the leading disjunction in Equation \eqref{eq:claim-support-status} is then empty.

\begin{definition}[Support semantics]
The support semantics of a semantically well-formed assurance case graph $G=(V,E,\tau,\lambda)$ is a set of binary classification functions $\semantics{G}_{supp} \subseteq [V \rightarrow \{\top,\bot\}]$ that satisfy constraints \ref{eq:supported-facts},\ref{eq:supportive-strategy},\ref{eq:base-support-status},\ref{eq:claim-support-status}.
\end{definition}

\begin{property}[Existence and Uniqueness]
\label{thm:existance-uniqueness-support}
Every finite, semantically well-formed assurance case graph $G=(V,E,\tau,\lambda)$ induces a unique support valuation $\semantics{G}_{supp} = \{ \sigma_G \}$.
\end{property}

\begin{proof}
The support value for a node $v$ is a function of the support value of its predecessors only. Since $G$ is finite and acyclic, we can define a strict ordering of the vertices in $V$ such that for each $v \in V$ and $u \in Pred(v)$, $u < v$. The set $\{u \in V | \forall u' \in V. \ u \leq u'\}$ are the sources of the assurance case graph that have no predecessors. $\sigma_G(v)$ is assigned for all sources as defined by constraints \ref{eq:supported-facts} and \ref{eq:base-support-status}. Moreover, $\sigma_G(v)$ is uniquely defined by the support value of the predecessors of $v$ as defined by constraints  \ref{eq:supportive-strategy} and \ref{eq:claim-support-status}. By induction, two support valuations must agree on the value of the sources, and for each node, if they agree on the value of the predecessors, they must agree on the value of the node.
\end{proof}

A claim $c$ is \emph{established} by $G$, written $G\Vdash c$, if and only if $\sigma_G(c)=\top$. If $\sigma_G(c)=\bot$, the claim is \emph{unsupported}, meaning that the assurance case does not establish the claim, and it does not mean that the proposition represented by the claim is false. The proof of Property \ref{thm:existance-uniqueness-support} is constructive, and Algorithm \ref{alg:compute-support-valuation} is directly derived from it. It sorts the nodes topologically and evaluates their defining equation in that order. The algorithm returns a conflict for semantically ill-formed assurance cases.

\begin{algorithm}[t]
\caption{\textsc{ComputeSupportValuation}}
\label{alg:compute-support-valuation}
\begin{algorithmic}[1]
\Require A finite, structurally well-formed, acyclic assurance case graph
$G=(V,E,\tau,\lambda)$
\Ensure The support valuation $\sigma_G$, or a conflict error
\State $(v_1,\ldots,v_n)\gets\operatorname{TopologicalSort}(G)$
\State Initialize $\sigma:V\rightarrow\{\bot,\top\}$
\For{$i\gets 1$ to $n$}
    \State $v\gets v_i$
    \If{$\tau(v)=\mathit{fact}$}
        \State $\sigma(v)\gets\top$
    \ElsIf{$\tau(v)=\mathit{strategy}$}
        \State $\sigma(v)\gets
        \left(\displaystyle\bigwedge_{u\in\operatorname{Supp}(v)}
        \sigma(u)\right)
        \land
        \left(\displaystyle\bigwedge_{u\in\operatorname{Att}(v)}
        \neg\sigma(u)\right)$
    \ElsIf{$\tau(v)\in\{\mathit{evidence},\mathit{assumption}\}$}
        \State $\sigma(v)\gets
        \displaystyle\bigwedge_{s\in\operatorname{Att}(v)}
        \neg\sigma(s)$
    \Else \Comment{$\tau(v)=\mathit{claim}$}
        \State $S^+\gets\displaystyle\bigvee_{s\in\operatorname{Supp}(v)}\sigma(s)$
        \State $S^-\gets\displaystyle\bigvee_{s'\in\operatorname{Att}(v)}\sigma(s')$
        \If{$S^+ = \top \land S^- = \top$}
            \State \Return $conflict(v)$
        \EndIf
        \State $\sigma(v)\gets S^+\land\neg S^-$
    \EndIf
\EndFor
\State \Return $\sigma$
\end{algorithmic}
\end{algorithm}

In Algorithm \ref{alg:compute-support-valuation} we use a topological sort to rank the nodes, and then follow that ranking to compute each node's value. The topological sort takes $O(|V|+|E|)$ time, and each node and edge is thereafter examined a constant number of times, so the complete support valuation is computed in $O(|V|+|E|)$ time and $O(|V|)$ additional space. The efficiency of this algorithm comes at a price of loss of information that is due to the abstraction of the status of a node into a binary classification. After this analysis is carried out, it is no longer possible to distinguish between a claim that has been proved to be false, and a claim that is supported by a dubious strategy, since they both result in the claim being unsupported. A better support semantics would involve a three-valued support valuation function which is the focus of next section.

\FloatBarrier

\section{Propositional Semantics}
\label{sec:propositional-semantics}

The propositional semantics interprets the nodes of an assurance case graph as propositions, and the graph itself as a propositional theory, namely a set of logical constraints among these propositions. A claim is established if it is entailed by the theory. It is also natural to ask whether a claim is refuted in the sense of its negation being entailed by the theory. Of course, there are claims that are neither established nor refuted, and that are simply left undetermined.

Let us associate every node $v\in V$ with a propositional variable $\phi_v$. For claims, facts, evidence, and assumptions, $\phi_v$ denotes that the proposition represented by the node holds. For a strategy node $s$, $\phi_s$ denotes that the strategy is applicable or enabled. Given an edge $e=(u,v)\in E$ and a node $x \in \{u,v\}$, let us define the signed literal as follows:

\begin{equation}
\operatorname{lit}_e(x) \triangleq
\begin{cases}
\phi_x, & \lambda(e)=\mathit{support},\\
\neg\phi_x, & \lambda(e)=\mathit{attack}.
\end{cases}
\label{eq:signed-literal}
\end{equation}

A strategy $s$ is applicable only when its (signed) premises are met:

\begin{equation}
\phi_s
\leftrightarrow
\operatorname{Pre}(s) 
\equiv 
\bigwedge_{u\in\operatorname{Pred}(s)}
\operatorname{lit}_{(u,s)}(u)
=
\left(
\bigwedge_{u\in\operatorname{Supp}(s)}\phi_u
\right)
\land
\left(
\bigwedge_{u\in\operatorname{Att}(s)}\neg\phi_u
\right).
\label{eq:strategy-premise}
\end{equation}

An applicable strategy \(s\) supports its conclusion. Thus, for every output edge $(s,v)$, we have that $\phi_s \rightarrow \operatorname{lit}_{(s,v)}(v)$. Notice that the role of the implication is important in this case. If one instead imposed $\phi_s\leftrightarrow\phi_v$, a conclusion established independently or by another strategy would incorrectly force $\phi_s$ to hold, introducing unintended backward reasoning from conclusions to strategies. The constraint defined by a strategy \(s\) can be written compactly as a single implication:

\begin{equation}
\left(
\bigwedge_{u\in\operatorname{Pred}(s)}
\operatorname{lit}_{(u,s)}(u)
\right)
\rightarrow
\left(
\bigwedge_{v\in\operatorname{Succ}(s)}
\operatorname{lit}_{(s,v)}(v)
\right).
\label{eq:guarded-strategy}
\end{equation}

The auxiliary variable $\phi_s$, however, preserves the graph structure and is useful for diagnostics, although Equation \eqref{eq:guarded-strategy} shows that it could in principle be eliminated. If the signed premise is false, the strategy places no restriction on any successor. Each successor may still be true or false because of other strategies or because it is not otherwise constrained. This captures the idea that if a strategy is not enabled, then the particular argument it represents does not hold, but the claim may still be established by other means.

Facts are asserted unconditionally. For every node $f \in V$ with $\tau(f)=\mathit{fact}$, $\phi_f$ is true. For non-fact base nodes $b$ (i.e., evidence or assumption), we have that \(\phi_b \leftrightarrow \bigwedge_{s\in\operatorname{Att}(b)}\neg\phi_s\). Again the empty conjunction is interpreted as $\top$, so the proposition represented by an evidence or assumption node with no attacking predecessors is assumed to hold. Claims with no predecessors, by contrast, carry no default truth constraint and may be true or false.

The conjunction of the constraints defined by each node yields the theory of the assurance case. Let $V_F$, $V_B$, and $V_S$ denote the sets of fact, non-fact base, and strategy nodes, respectively. The propositional theory generated by an assurance case is the following:

\begin{equation}
\begin{split}
\Phi_G \triangleq {}&
\bigwedge_{f\in V_F}\phi_f
\\
&{}\land
\bigwedge_{b\in V_B}
\left[
\phi_b
\leftrightarrow
\bigwedge_{s\in\operatorname{Att}(b)}\neg\phi_s
\right]
\\
&{}\land
\bigwedge_{s\in V_S}
\left[
\phi_s\leftrightarrow\operatorname{Pre}(s)
\right]
\\
&{}\land
\bigwedge_{s\in V_S}
\bigwedge_{v\in\operatorname{Succ}(s)}
\left[
\phi_s\rightarrow\operatorname{lit}_{(s,v)}(v)
\right].
\end{split}
\label{eq:global-propositional-theory}
\end{equation}

\begin{definition}[Semantically Ill-Formed Assurance Case]
\label{def:prop-ill-formed}
A structurally well-formed assurance case graph $G=(V,E,\tau,\lambda)$ is \emph{semantically ill-formed} for the propositional semantics if $\Phi_G$ is unsatisfiable.  Otherwise, the assurance case is \emph{semantically well-formed}.
\end{definition}

For a semantically well-formed graph, a \emph{model} \(M\) of $\Phi_G$ is a truth assignment to the variables $\{\phi_v\mid v\in V\}$ under which $\Phi_G$ holds, written \(M \models \Phi_G\).

\begin{definition}[Propositional semantics]
\label{eq:prop-semantics}
The propositional semantics of a semantically well-formed assurance case graph $G=(V,E,\tau,\lambda)$ is the set of models of its propositional theory: $\semantics{G}_{prop} \triangleq \mathcal M_G = \{\,M : M\models\Phi_G\,\}$.
\end{definition}

Whereas the support semantics assigns each graph the single valuation $\sigma_G$, the propositional semantics assigns it a set of models, one for each way of resolving the truth values that the theory leaves open. The propositional semantics defines a three-valued support valuation  $\eta_\Phi:V\rightarrow\{\bot,\mathord{?},\top\}$ defined as follows:

\begin{equation}
\eta_\Phi(v)=
\begin{cases}
\top ,
  & \Phi_G\models\phi_v
    \quad(\text{i.e. }\Phi_G\land\neg\phi_v\text{ is unsatisfiable}),\\
\bot,
  & \Phi_G\models\neg\phi_v
    \quad(\text{i.e. }\Phi_G\land\phi_v\text{ is unsatisfiable}),\\
\mathord{?},
  & \text{otherwise}.
\end{cases}
\label{eq:prop-valuation}
\end{equation}

A node is valued $\top$ when every model of the theory makes its proposition true, $\bot$ when every model makes it false, and $\mathord{?}$ otherwise.  In the last case both $\Phi_G\land\phi_v$ and $\Phi_G\land\neg\phi_v$ are satisfiable, meaning that the assurance case admits models in which $v$ holds and models in which it does not.

Beyond the status of individual nodes, the propositional encoding lets us compare the alternative arguments that reach a claim.  Consider two strategies $s_1$ and $s_2$ that share a conclusion---either both supporting a claim $c$, or both attacking it.  Each is enabled on a set of models, $\mathcal M_G(s_i) \triangleq \{M\in\mathcal M_G : M\models\phi_{s_i}\}$.

\begin{definition}[Strategy Subsumption]
\label{def:strategy-subsumption}
Given two strategies \(s_1\) and \(s_2\) both supporting or attacking a claim \(c\), we say that$s_1$ is \emph{subsumed} by $s_2$, written $s_1\sqsubseteq_G s_2$, if

\begin{equation}
\Phi_G\models\phi_{s_1}\rightarrow\phi_{s_2},
\qquad\text{equivalently, if }\
\Phi_G\land\phi_{s_1}\land\neg\phi_{s_2}\ \text{is unsatisfiable.}
\label{eq:strategy-subsumption}
\end{equation}
\end{definition}

Two entailment checks and one satisfiability check then classify any pair of (both supporting or both attacking) strategies with a common conclusion:

\begin{itemize}
\item if $s_1\sqsubseteq_G s_2$ and $s_2\sqsubseteq_G s_1$, the strategies are \emph{equivalent}, $\Phi_G\models\phi_{s_1}\leftrightarrow\phi_{s_2}$, and either may replace the other;
\item if exactly one subsumption holds, the subsumed strategy is \emph{redundant};
\item if $\Phi_G\models\neg(\phi_{s_1}\land\phi_{s_2})$, the strategies are \emph{disjoint} and are never enabled together;
\item if neither subsumption holds but $\Phi_G\land\phi_{s_1}\land\phi_{s_2}$ is satisfiable, the strategies \emph{overlap}, each enabled in models the other is not while agreeing on a common set.
\end{itemize}

Algorithm \ref{alg:propositional-semantics} constructs the valuation $\eta_\Phi$ by first building the propositional theory $\Phi_G$ and then checking entailment for each node. The theory $\Phi_G$ is built by a single traversal of the graph.  The \textsc{ConstructTheory} function builds $\Phi_G$ while \textsc{ExtractValuation} first tests $\Phi_G$ for consistency---rejecting graphs that are semantically ill-formed ---and then computes $\eta_\Phi(v)$ for every node by the two entailment queries of Equation \eqref{eq:prop-valuation}.

\begin{algorithm}[t!]
\caption{\textsc{PropositionalValuation}}
\label{alg:propositional-semantics}
\begin{algorithmic}[1]
\Function{ConstructTheory}{$G=(V,E,\tau,\lambda)$}
\State $\Gamma\gets\emptyset$
\For{each fact $f$}
    \State $\Gamma\gets\Gamma\cup\{\phi_f\}$
\EndFor
\For{each evidence or assumption node $b$}
    \State $D_b\gets
    \{s\in\operatorname{Pred}(b)\mid\lambda(s,b)=\mathit{attack}\}$
    \State $\Gamma\gets\Gamma\cup
    \left\{
    \phi_b\leftrightarrow
    \bigwedge_{s\in D_b}\neg\phi_s
    \right\}$
\EndFor
\For{each strategy $s$}
    \State $P_s\gets\top$
    \For{each predecessor $u\in\operatorname{Pred}(s)$}
        \If{$\lambda(u,s)=\mathit{support}$}
            \State $P_s\gets P_s\land\phi_u$
        \Else
            \State $P_s\gets P_s\land\neg\phi_u$
        \EndIf
    \EndFor
    \State $\Gamma\gets\Gamma\cup\{\phi_s\leftrightarrow P_s\}$
    \For{each successor $v\in\operatorname{Succ}(s)$}
        \If{$\lambda(s,v)=\mathit{support}$}
            \State $\Gamma\gets\Gamma\cup\{\phi_s\rightarrow\phi_v\}$
        \Else
            \State $\Gamma\gets\Gamma\cup\{\phi_s\rightarrow\neg\phi_v\}$
        \EndIf
    \EndFor
\EndFor
\State \Return $\Gamma$
\EndFunction
\Statex
\Function{ExtractValuation}{$G$}
\State $\Gamma\gets\Call{ConstructTheory}{G}$
\If{$\operatorname{UNSAT}(\Gamma)$}
    \State \Return ill-formed
\EndIf
\For{each node $v\in V$}
    \If{$\operatorname{UNSAT}(\Gamma\cup\{\neg\phi_v\})$}
        \State $\eta_\Phi(v)\gets\top$
    \ElsIf{$\operatorname{UNSAT}(\Gamma\cup\{\phi_v\})$}
        \State $\eta_\Phi(v)\gets\bot$
    \Else
        \State $\eta_\Phi(v)\gets\mathord{?}$
    \EndIf
\EndFor
\State \Return $\eta_\Phi$
\EndFunction
\end{algorithmic}
\end{algorithm}

The construction of the theory is linear in the size of the graph, with complexity $O(|V|+|E|)$. The valuation queries inherit the complexity of propositional satisfiability which is NP-complete.

\FloatBarrier

\section{Baconian Confidence Analysis}
\label{sec:baconian-confidence}

Baconian confidence is derived from an analysis of the \emph{defeaters} that are present in an assurance argument. Recall that in our normal model, a defeater is a node that attacks another node. The defeaters are classified into \emph{active}, \emph{resolved}, or \emph{open}. Active defeaters hold true and represent the reasons why the assurance case does not support the top claim. Open defeaters are also doubts that the assurance case is sufficient to support the top claim, but they may or may not hold true. Resolved defeaters are those that have been shown to be false and therefore do not represent a threat to the validity of the assurance case. Active and open defeaters measure the effort that would be required to establish the top claim, while resolved defeaters keep track of the work that has been completed towards a sound argument.

The Baconian analysis is based on a three-valued \emph{support indicator }$\eta:V\rightarrow\{\bot,\mathord{?},\top\}$, and therefore can be defined over both the support semantics of Section \ref{sec:support-semantics} ($\eta(v)=\sigma_G(v)$) and the propositional semantics of Section \ref{sec:propositional-semantics} (\(\eta(v) = \eta_\Phi(v)\)).

The normal model supports multi-legged arguments. This means that a claim can be supported by multiple strategies. These strategies may rely on different sub-claims, each with their own sets of active, resolved, and open defeaters. For example, consider a claim $c$ which is supported by a strategy $s_1$ and a strategy $s_2$. Since one valid sub-argument is enough to establish the claim, it might be useful to consider which of the two is more defensible based on the defeaters that can be found in the sub-arguments. The next two subsections explore two options. In Section \ref{sec:single-support-baconian}, we present an approach that makes a local decision at each claim, selecting a single supporting strategy: the best available argument when the claim is supported, and otherwise the argument that comes closest to supporting it, whose residual defeaters measure the effort still required. In Section \ref{sec:baconian-selection} we present a more general approach that considers all possible choices and formulates two optimization problems to find the best and worst selection of supporting strategies, resulting in two bounds for the Baconian profile.

\subsection{Single support selection}
\label{sec:single-support-baconian}

We start with the definition of the local defeater classification. For a node $v$, the locally active, open, and resolved defeaters of $v$ under $\eta$ are defined as follows:

\begin{align}
\operatorname{LAct}_{\eta}(v)
&\triangleq
\{(u,v)\in Att(v)\mid\eta(u)=\top\},
\label{eq:local-active-defeaters}
\\
\operatorname{LOpen}_{\eta}(v)
&\triangleq
\{(u,v)\in Att(v)\mid\eta(u)=\mathord{?}\},
\label{eq:local-open-defeaters}
\\
\operatorname{LRes}_{\eta}(v)
&\triangleq
\{(u,v)\in Att(v)\mid\eta(u)=\bot\},
\label{eq:local-resolved-defeaters}
\end{align}

where the open set is always empty when \(\eta = \sigma_G\). The local defeaters of a node account only for the attacks aimed directly at it. To capture the defeaters of the whole argument, we associate with every node $v$ three sets: $\operatorname{Act}_{\eta}(v)$, $\operatorname{Open}_{\eta}(v)$, and $\operatorname{Res}_{\eta}(v)$, which contain the active, open, and resolved defeaters, respectively, accumulated along the argument that supports $v$. These sets are defined by propagation from the sources toward the sinks, with one rule per node type as follows. For every fact $f$, we have that $\operatorname{Act}_{\eta}(f)=\operatorname{Open}_{\eta}(f)=\operatorname{Res}_{\eta}(f)=\emptyset$. For every evidence or assumption node $b$, $\operatorname{Act}_{\eta}(b) = \operatorname{LAct}_{\eta}(b)$,$\operatorname{Open}_{\eta}(b) = \operatorname{LOpen}_{\eta}(b)$, and $\operatorname{Res}_{\eta}(b) = \operatorname{LRes}_{\eta}(b)$ because they can only be attacked.  For every strategy $s$, instead, we consider not only the local defeaters, but we also accumulate the defeaters of all supporting predecessors because they are all required to support the conclusion:

\begin{align}
\operatorname{Act}_{\eta}(s)
&=
\operatorname{LAct}_{\eta}(s)
\cup
\bigcup_{u\in\operatorname{Supp}(s)}
\operatorname{Act}_{\eta}(u),
\label{eq:baconian-strategy-active}
\\
\operatorname{Open}_{\eta}(s)
&=
\operatorname{LOpen}_{\eta}(s)
\cup
\bigcup_{u\in\operatorname{Supp}(s)}
\operatorname{Open}_{\eta}(u),
\label{eq:baconian-strategy-open}
\\
\operatorname{Res}_{\eta}(s)
&=
\operatorname{LRes}_{\eta}(s)
\cup
\bigcup_{u\in\operatorname{Supp}(s)}
\operatorname{Res}_{\eta}(u).
\label{eq:baconian-strategy-resolved}
\end{align}

It is convenient to name the cardinalities of these sets. For a node $v$, let \(a_{\eta}(v) \triangleq |\operatorname{Act}_{\eta}(v)|\), \(o_{\eta}(v) \triangleq |\operatorname{Open}_{\eta}(v)|\), \(r_{\eta}(v) \triangleq |\operatorname{Res}_{\eta}(v)|\) be the numbers of active, open, and resolved defeaters accumulated along the argument supporting $v$.

Claims deserve a special treatment because they can be supported by several alternative strategies. While the supporting predecessors of a strategy are considered all essentials, only one supporting strategy is needed for a claim. Thus, a selection has to be made in order to determine which defeaters are inherited by the claim.  This is reasonable because otherwise a claim resting on one strong argument would be penalized for the weaknesses of alternatives it does not rely on.  This requires fixing a \emph{selection policy}, which is a deterministic rule that maps each claim to a supporting strategy.

For a claim $c$ with $\operatorname{Supp}(c)\neq\emptyset$, let \(\operatorname{Avail}_{\eta}(c) \triangleq \{s\in\operatorname{Supp}(c)\mid\eta(s)=\top\}\)be the set of \emph{available} supporting strategies. Any deterministic rule mapping each claim $c$ to some strategy $s\in\operatorname{Supp}(c)$ yields a well-defined semantics, but a \emph{rational} policy observes the following constraint: when $\operatorname{Avail}_{\eta}(c)\neq\emptyset$, the selected strategy must be drawn from $\operatorname{Avail}_{\eta}(c)$. Rationality captures the idea that if a supported argument exists, the policy ought to use it rather than relying on a fallacious one. To reason about rational policies, we first need to introduce a coherence property for \(\eta\).

\begin{definition}[Coherent Indicator]
\label{def:coherent-indicator}
A support indicator $\eta$ of a semantically well-formed assurance graph \(G\) is \emph{coherent} if, for every node $v$:

\begin{enumerate}
\item if $\eta(v)=\top$ then every attacking predecessor $u\in\operatorname{Att}(v)$ has $\eta(u)=\bot$;
\item if $v$ is a strategy with $\eta(v)=\top$ then, in addition, every supporting predecessor $u\in\operatorname{Supp}(v)$ has $\eta(u)=\top$; and
\item if $v$ is a claim then $\operatorname{Avail}_{\eta}(v)\neq\emptyset$ implies $\eta(v)=\top$.
\end{enumerate}
\end{definition}

\begin{lemma}[Coherence of support and propositional indicators]
\label{lem:coherence-instantiations}
The support valuation $\sigma_G$ and the propositional valuation \(\eta_\Phi\) of a semantically well-formed assurance case \(G\)  are coherent.
\end{lemma}

\begin{proof}
We verify the three conditions of Definition \ref{def:coherent-indicator} for each instantiation.

\emph{(Support semantics)}  Let $\eta=\sigma_G$.  If $\sigma_G(v)=\top$ then $v$ is supported and, by Equations \eqref{eq:base-support-status} and \eqref{eq:claim-support-status}, a supported base node or claim has no supported attacker, so every attacking predecessor $u$ satisfies $\sigma_G(u)=\bot$, which proves the first property of a coherent indicator. If $s$ is a strategy with $\sigma_G(s)=\top$, then by Equation \eqref{eq:supportive-strategy} every supporting input is supported and every attacking input is unsupported, so $\sigma_G(u)=\top$ for every $u\in\operatorname{Supp}(s)$, which proves the second property of a coherent indicator.  If $\operatorname{Avail}_{\sigma_G}(c)\neq\emptyset$, then $c$ has a supported supporting strategy and, by semantic well-formedness, no supported attacking strategy, so Equation \eqref{eq:claim-support-status} gives $\sigma_G(c)=\top$, which proves the third property of a coherent indicator.

\emph{(Propositional semantics)}  Let $\eta=\eta_\Phi$ with $\Phi_G$ consistent.  If $\eta_\Phi(v)=\top$ then $\Phi_G\models\phi_v$. Because attacking predecessors $u$ of $v$ induce the implication $\phi_u\rightarrow\neg\phi_v$ in $\Phi_G$, it must be the case that $\Phi_G\models\neg\phi_u$, and therefore $\eta_\Phi(u)=\bot$, which proves the first property of a coherent indicator.  If $s$ is a strategy with $\eta_\Phi(s)=\top$, then $\Phi_G\models\phi_s$. The strategy equivalence $\phi_s\leftrightarrow\operatorname{Pre}(s)$ then entails every supporting premise and the negation of every attacking premise: $\Phi_G\models\phi_u$ and $\eta_\Phi(u)=\top$ for every $u\in\operatorname{Supp}(s)$, which proves the second property of a coherent indicator.  Finally, if $\operatorname{Avail}_{\eta_\Phi}(c)\neq\emptyset$, then there exists a supporting strategy $s$ of $c$ such that \(\Phi_G \models \phi_s\).  The theory \(\Phi_G\) includes the constraint $\phi_s\rightarrow\phi_c$, which means that $\Phi_G\models\phi_c$, and therefore $\eta_\Phi(c)=\top$, which proves the third property of a coherent indicator.
\end{proof}

\begin{lemma}[Available Support Implies Defeater Resolution]
\label{lem:available-no-active-open}
Let $\eta$ be a coherent support indicator of an assurance graph \(G\).  Then every node $v\in V$ with $\eta(v)=\top$ satisfies \(\operatorname{Act}_{\eta}(v)=\operatorname{Open}_{\eta}(v)=\emptyset\). In particular, for every claim $c$, \(\operatorname{Avail}_{\eta}(c)\neq\emptyset \Rightarrow a_{\eta}(c)=o_{\eta}(c)=0\).
\end{lemma}

\begin{proof}
We prove the first statement by induction over a topological ordering, and the second will naturally follow.  A fact has empty sets by definition.  If $b$ is an evidence or assumption node with $\eta(b)=\top$, coherence (1) implies that for every attacker $a \in Att(b)$, $\eta(a)=\bot$, which means that $\operatorname{LAct}_{\eta}(b)=\operatorname{LOpen}_{\eta}(b)
=\emptyset$. If $s$ is a strategy with $\eta(s)=\top$, coherence (1) also implies that $\operatorname{LAct}_{\eta}(b)=\operatorname{LOpen}_{\eta}(b)
=\emptyset$, and coherence (2) makes every supporting predecessor $u$ satisfy $\eta(u)=\top$. By the induction hypothesis, each such $u$ has empty active and open sets, so the inherited unions are empty and $\operatorname{Act}_{\eta}(s)=\operatorname{Open}_{\eta}(s)=\emptyset$. Finally, let $c$ be a claim with $\eta(c)=\top$.  Coherence (1) implies that its local active and open sets are empty.  If $\operatorname{Avail}_{\eta}(c)=\emptyset$ the claim inherits empty local sets; otherwise a rational strategy $s_c^\star$ will select an available strategy such that $\eta(s_c^\star)=\top$, which implies that its active and open sets are empty, and therefore$\operatorname{Act}_{\eta}(c)=\operatorname{Open}_{\eta}(c)=\emptyset$. Finally, if for a claim $c$ we have $\operatorname{Avail}_{\eta}(c)\neq\emptyset$ then coherence (3) gives $\eta(c)=\top$, so $c$ falls under the case just proved and $a_{\eta}(c)=o_{\eta}(c)=0$.
\end{proof}

The selection policy we adopt in this paper is a rational policy that aims at selecting the best available  strategy. When at least one supporting strategy is available for a claim $c$, every candidate $s\in\operatorname{Avail}_{\eta}(c)$ has $\eta(s)=\top$,  and by Lemma \ref{lem:available-no-active-open}  $a_{\eta}(s)=o_{\eta}(s)=0$. Thus, the selection criterion can only be based on the number of resolved defeaters which is a proxy for the level of scrutiny that went into the sub-argument. When no supporting strategy is available, we select the strategy carrying the fewest unresolved defeaters, breaking ties toward the most resolved. This selection criterion capture the effort that remains to be spent in trying to remove all defeaters from an sub-argument. Combining the two cases, for a claim $c$ with $\operatorname{Supp}(c)\neq\emptyset$ we select

\begin{equation}
s_c^\star
\in
\begin{cases}
\displaystyle
\underset{s\in\operatorname{Avail}_{\eta}(c)}{\operatorname{argmax}}\;
r_{\eta}(s),
& \operatorname{Avail}_{\eta}(c)\neq\emptyset,\\[2ex]
\displaystyle
\underset{s\in\operatorname{Supp}(c)}{\operatorname{argmin}}\;
\bigl(a_{\eta}(s)+o_{\eta}(s),\,-r_{\eta}(s)\bigr),
& \operatorname{Avail}_{\eta}(c)=\emptyset.
\end{cases}
\label{eq:best-supporting-strategy}
\end{equation}

\begin{definition}[Baconian Confidence of Claims]
\label{eq:baconian-claim-active}
Let $c$ be a claim in a semantically well-formed assurance case graph. If $\operatorname{Supp}(c)\neq\emptyset$, then, with $s_c^\star$ as in Equation \eqref{eq:best-supporting-strategy},

\begin{align}
\operatorname{Act}_{\eta}(c)
&=
\operatorname{LAct}_{\eta}(c)
\cup
\operatorname{Act}_{\eta}(s_c^\star),
\\
\operatorname{Open}_{\eta}(c)
&=
\operatorname{LOpen}_{\eta}(c)
\cup
\operatorname{Open}_{\eta}(s_c^\star),
\label{eq:baconian-claim-open}
\\
\operatorname{Res}_{\eta}(c)
&=
\operatorname{LRes}_{\eta}(c)
\cup
\operatorname{Res}_{\eta}(s_c^\star).
\label{eq:baconian-claim-resolved}
\end{align}

If $\operatorname{Supp}(c)=\emptyset$, the claim has no supporting strategy from which to inherit, and \(\operatorname{Act}_{\eta}(c) = \operatorname{LAct}_{\eta}(c)\), \(\operatorname{Open}_{\eta}(c)= \operatorname{LOpen}_{\eta}(c)\), and \(\operatorname{Res}_{\eta}(c) = \operatorname{LRes}_{\eta}(c).\)
\end{definition}

Notice that using sets rather than numeric addition prevents the same attack edge from being counted more than once when the assurance case is a directed acyclic graph with shared sub-arguments.  If path occurrences rather than distinct attack edges are to be counted, the set unions can be replaced by multiset unions. With the three sets defined for every node, we can now define the Baconian profile for each node. Let the total number of identified defeaters be \(n_{\eta}(v) \triangleq a_{\eta}(v)+o_{\eta}(v)+r_{\eta}(v)\).

\begin{definition}[Baconian Confidence Profile]
\label{eq:baconian-profile}
The Baconian confidence profile of $v$ under $\eta$ is \(\mathcal{B}_{\eta}(v) \triangleq \left\langle \eta(v),a_{\eta}(v),o_{\eta}(v),r_{\eta}(v) \right\rangle\).
\end{definition}

The first element of the confidence profile indicates the status of the node that distinguishes between defeated and simply unsupported nodes. This information is needed because  $a_{\eta}(v)$ and $o_{\eta}(v)$ could be both zero and yet $v$ could be unsupported. We refrain from computing derivative values for the confidence such as $(a_{\eta}(v) + o_{\eta}(v))/r_{\eta}(v)$. Unfortunately, the interpretation of these derived quantities is not straightforward. We believe that the full profile contains enough information to allow a human assessor to make a judgment about the confidence of the claim. Under the support semantics $o_{\eta}\equiv0$, and the profile reduces to $\langle\eta(v),a_{\eta}(v),r_{\eta}(v)\rangle$.

\begin{algorithm}[ht]
\caption{\textsc{ComputeBaconianConfidence}}
\label{alg:compute-baconian-confidence}
\begin{algorithmic}[1]
\Require A structurally well-formed assurance case graph
$G=(V,E,\tau,\lambda)$ and a coherent support indicator
$\eta:V\rightarrow\{\bot,\mathord{?},\top\}$
\Ensure Baconian profiles $\mathcal{B}_{\eta}(v)$ for all $v\in V$
\State $(v_1,\ldots,v_n)\gets\operatorname{TopologicalSort}(G)$
\For{$i\gets 1$ to $n$}
    \State $v\gets v_i$
    \State $L_A\gets
    \{(u,v)\mid u\in\operatorname{Att}(v),\ \eta(u)=\top\}$
    \State $L_O\gets
    \{(u,v)\mid u\in\operatorname{Att}(v),\ \eta(u)=\mathord{?}\}$
    \State $L_R\gets
    \{(u,v)\mid u\in\operatorname{Att}(v),\ \eta(u)=\bot\}$

    \If{$\tau(v)=\mathit{fact}$}
        \State $\operatorname{Act}(v),\operatorname{Open}(v),
        \operatorname{Res}(v)\gets\emptyset,\emptyset,\emptyset$

    \ElsIf{$\tau(v)\in
    \{\mathit{evidence},\mathit{assumption}\}$}
        \State $\operatorname{Act}(v),\operatorname{Open}(v),
        \operatorname{Res}(v)\gets L_A,L_O,L_R$

    \ElsIf{$\tau(v)=\mathit{strategy}$}
        \State $\operatorname{Act}(v),\operatorname{Open}(v),
        \operatorname{Res}(v)\gets L_A,L_O,L_R$
        \For{each $u\in\operatorname{Supp}(v)$}
            \State $\operatorname{Act}(v)\gets
            \operatorname{Act}(v)\cup\operatorname{Act}(u)$
            \State $\operatorname{Open}(v)\gets
            \operatorname{Open}(v)\cup\operatorname{Open}(u)$
            \State $\operatorname{Res}(v)\gets
            \operatorname{Res}(v)\cup\operatorname{Res}(u)$
        \EndFor

    \Else \Comment{$\tau(v)=\mathit{claim}$}
        \State $Q\gets
        \{s\in\operatorname{Supp}(v)\mid\eta(s)=\top\}$
        \If{$\operatorname{Supp}(v)=\emptyset$}
            \State $\operatorname{Act}(v),\operatorname{Open}(v),
            \operatorname{Res}(v)\gets L_A,L_O,L_R$
        \ElsIf{$Q\neq\emptyset$}
            \State $s^\star\gets
            \operatorname{argmax}_{s\in Q}
            |\operatorname{Res}(s)|$
            \Comment{$|\operatorname{Act}(s)|=|\operatorname{Open}(s)|=0$ for
            $s\in Q$}
            \State $\operatorname{Act}(v)\gets
            L_A\cup\operatorname{Act}(s^\star)$
            \State $\operatorname{Open}(v)\gets
            L_O\cup\operatorname{Open}(s^\star)$
            \State $\operatorname{Res}(v)\gets
            L_R\cup\operatorname{Res}(s^\star)$
        \Else \Comment{unsupported}
            \State $s^\star\gets
            \operatorname{argmin}_{s\in\operatorname{Supp}(v)}
            (|\operatorname{Act}(s)|+|\operatorname{Open}(s)|,
            -|\operatorname{Res}(s)|)$
            \State $\operatorname{Act}(v)\gets
            L_A\cup\operatorname{Act}(s^\star)$
            \State $\operatorname{Open}(v)\gets
            L_O\cup\operatorname{Open}(s^\star)$
            \State $\operatorname{Res}(v)\gets
            L_R\cup\operatorname{Res}(s^\star)$
        \EndIf
    \EndIf

    \State $\mathcal{B}_{\eta}(v)\gets
    \langle
    \eta(v),
    |\operatorname{Act}(v)|,
    |\operatorname{Open}(v)|,
    |\operatorname{Res}(v)|
    \rangle$
\EndFor
\State \Return $\mathcal{B}_{\eta}$
\end{algorithmic}
\end{algorithm}

Algorithm \ref{alg:compute-baconian-confidence} computes the profile of every node in a single topological pass, given the support indicator $\eta$. With explicit edge sets, formula construction and topological traversal are linear in $|V|+|E|$.

\subsection{Selection-Dependent Baconian Confidence}
\label{sec:baconian-selection}

The preceding formulation associates a single Baconian profile with each claim by making a local decision.  This yields a simple compositional analysis and a single profile per claim, but the greedy, per-claim commitment may not be optimal and does not represent the full range of Baconian profiles generated by an assurance graph.  The following examples show why the local selection may not be optimal.

\begin{figure}[t]
\centering
\includegraphics[width=0.8\linewidth]{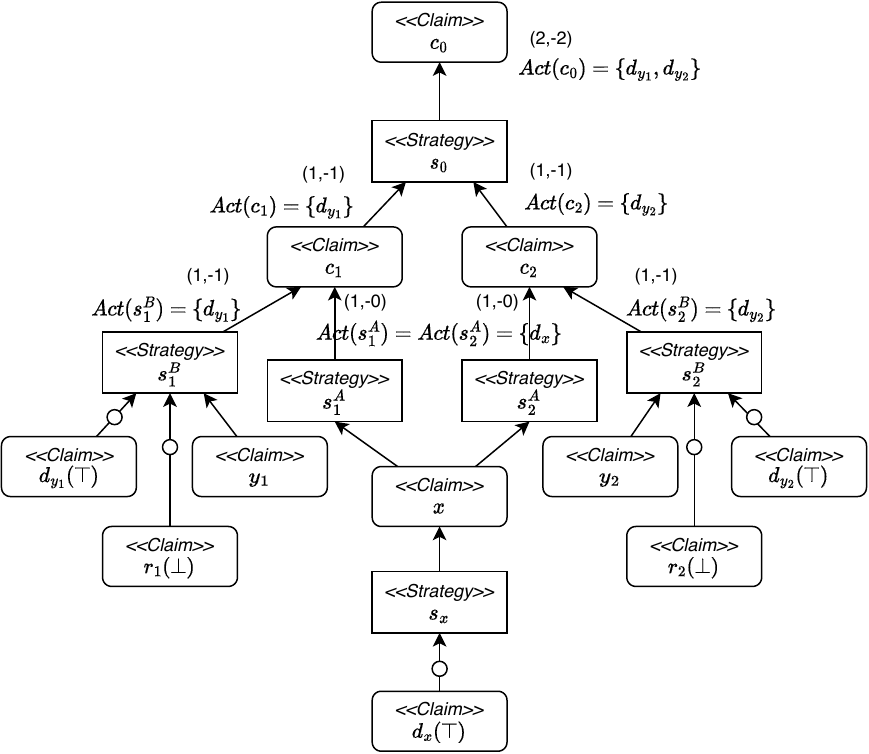}
\label{fig:optimization_case}
\end{figure}

\begin{example}[Local Greedy Selection Can Be Suboptimal on DAGs]
\label{ex:greedy-suboptimal}
On tree-shaped assurance cases the greedy local policy is globally optimal with respect to the objectives used in the definition of \(s^\star\). On DAGs, however, sub-arguments can share an attacked node, and because the set union de-duplicates the shared defeater, the greedy criterion can commit to branches that fail to exploit this sharing. Consider the assurance case fragment shown in Figure \ref{fig:optimization_case}. The target top-level claim $c_0$ is supported by strategy $s_0$ with two supporting premises $c_1$ and $c_2$, each having two supporting strategies.  Let $s_1^A,s_2^A$ both rely on a shared attacked node $x$ with one active attacker $d_x$ (edges $x\to s_1^A$ and $x\to s_2^A$).  Let $s_1^B$ rely on a private node $y_1$ with one active attacker $d_{y_1}$ and additionally carry one resolved local attacker $r_1$; symmetrically for $s_2^B,y_2,d_{y_2},r_2$.  The per-branch profiles are:

\[
\begin{array}{c|cc}
& \text{via }x\text{ (A-branch)} & \text{private (B-branch)} \\
\hline
c_1 & (a{+}o,\,-r)=(1,0) & (1,-1) \\
c_2 & (1,0) & (1,-1)
\end{array}
\]

At each claim the leading components tie, so greedy's secondary criterion (maximize $r$) picks the B-branches.  Propagating the union to $c_0$ gives $\operatorname{Act}(c_0)=\{d_{y_1},d_{y_2}\}$, hence $(a_\eta+o_\eta,-r_\eta)=(2,-2)$ at the target.  The global optimum, by contrast, selects $(s_1^A,s_2^A)$: both arguments share $x$, so the active defeater $d_x$ is counted once and$\operatorname{Act}(c_0)=\{d_x\}$, yielding $(1,0)$.  Lexicographically $(1,0)\prec(2,-2)$, so the greedy policy reports a strictly worse profile for the top-claim \(c_0\).
\end{example}

To address this problem, we define the Baconian profile as the result of an optimization problem.  Let $
C^+
\triangleq
\{c\in V\mid
  \tau(c)=\mathit{claim}\ \wedge\
  \operatorname{Supp}(c)\neq\emptyset\}
$ be the set of claims that have at least one supporting strategy. A \emph{strategy-selection policy} is a function $\pi:C^+\rightarrow V$ such that $\pi(c)\in\operatorname{Supp}(c)$ for every $c\in C^+$.  We write $\Pi_G$ for the set of all such policies. For a node $v$ and a policy $\pi$, let us define the positive argument $\mathcal{A}_{\pi}(v)$ selected for $v$ as follows:

\begin{align}
\mathcal{A}_{\pi}(v)
=
\begin{cases}
\{v\},
&
\tau(v)\in
\{\mathit{fact},\mathit{evidence},\mathit{assumption}\},
\\[2mm]
\{v\}
\displaystyle\cup
\bigcup_{u\in\operatorname{Supp}(v)}
\mathcal{A}_{\pi}(u),
&
\tau(v)=\mathit{strategy},
\\[4mm]
\{v\}\cup\mathcal{A}_{\pi}(\pi(v)),
&
v\in C^+.
\end{cases}
\label{eq:selected-argument-claim}
\end{align}

If a claim with no supporting strategy occurs in$\mathcal{A}_{\pi}(v)$, the selected argument is incomplete.  We write $\Pi_G(v)\subseteq\Pi_G$ for the selections for which $\mathcal{A}_{\pi}(v)$ contains no unsupported claim.  Thus $\Pi_G(v)$ is  the set of complete positive arguments for $v$. The defeaters attacking the selected argument are the attack edges whose targets occur in that argument:

\begin{equation}
D_{\pi}(v)
\triangleq
\{
(u,w)\in E
\mid
\lambda(u,w)=\mathit{attack},
\ w\in\mathcal{A}_{\pi}(v)
\}.
\label{eq:selected-argument-defeaters}
\end{equation}

Using sets of attack edges preserves the convention of the preceding analysis that a shared defeater is counted only once. For $\pi\in\Pi_G(v)$, define

\begin{align}
a_{\eta}^{\pi}(v)
&\triangleq
\left|
\{(u,w)\in D_{\pi}(v)\mid\eta(u)=\top\}
\right|,
\label{eq:selected-active-count}
\\
o_{\eta}^{\pi}(v)
&\triangleq
\left|
\{(u,w)\in D_{\pi}(v)\mid\eta(u)=\mathord{?}\}
\right|,
\label{eq:selected-open-count}
\\
r_{\eta}^{\pi}(v)
&\triangleq
\left|
\{(u,w)\in D_{\pi}(v)\mid\eta(u)=\bot\}
\right|.
\label{eq:selected-resolved-count}
\end{align}

The selection-dependent Baconian profile is $
\mathcal{B}_{\eta}^{\pi}(v)
\triangleq
\left\langle
\eta(v),
a_{\eta}^{\pi}(v),
o_{\eta}^{\pi}(v),
r_{\eta}^{\pi}(v)
\right\rangle .
$ Thus, we can now define the full range of a Baconian profile \(\mathfrak{B}_{\eta}(c)
\triangleq
\{
\mathcal{B}_{\eta}^{\pi}(c)
\mid
\pi\in\Pi_G(c)
\}\) for a target claim $c$. We can also search for an optimistic and pessimistic selection policy as follows:

\begin{equation}
\pi_{\mathsf{opt}}
\in
\operatorname*{argmin}_{\mathrm{lex}\atop\pi\in\Pi_G(c)}
\left(
a_{\eta}^{\pi}(c)+o_{\eta}^{\pi}(c),
-r_{\eta}^{\pi}(c)
\right), \qquad
\pi_{\mathsf{pes}}
\in
\operatorname*{argmax}_{\mathrm{lex}\atop\pi\in\Pi_G(c)}
\left(
a_{\eta}^{\pi}(c)+o_{\eta}^{\pi}(c),
-r_{\eta}^{\pi}(c)
\right).
\label{eq:baconian-optimistic-selection}
\end{equation}

The corresponding profile bounds are \(\mathcal{B}_{\eta}^{\mathsf{opt}}(c)
=
\mathcal{B}_{\eta}^{\pi_{\mathsf{opt}}}(c)\), \(\mathcal{B}_{\eta}^{\mathsf{pes}}(c)
=
\mathcal{B}_{\eta}^{\pi_{\mathsf{pes}}}(c)\).

\paragraph{Optimizing the selection.}

The extremal selections defined by Equations \eqref{eq:baconian-optimistic-selection}  can be computed by encoding the problem as a finite optimization over Boolean variables.  For every attack edge $e=(u,v)$, assign weights according to the status of the attacker under $\eta$:

\begin{equation}
\alpha_e
=
\begin{cases}
1, & \eta(u)=\top,\\
0, & \text{otherwise},
\end{cases}
\qquad
\omega_e
=
\begin{cases}
1, & \eta(u)=\mathord{?},\\
0, & \text{otherwise},
\end{cases}
\qquad
\rho_e
=
\begin{cases}
1, & \eta(u)=\bot,\\
0, & \text{otherwise}.
\end{cases}
\label{eq:attack-edge-weights}
\end{equation}

Thus $\alpha_e$, $\omega_e$, and $\rho_e$ are the active, open, and resolved weights of attack edge $e$. Introduce Boolean variables $x_{c,s}$ indicating that strategy $s$ is selected for claim $c$, and $y_v$ indicating that node $v$ occurs in the selected argument.  A valid selection satisfies the following constraints:

\begin{align}
y_{c_0}&=1,
\label{eq:target-in-argument}
\\
\sum_{s\in\operatorname{Supp}(c)}x_{c,s}
&=y_c,
&& \forall\, c\in C^+,
\label{eq:claim-selects-one}
\\
x_{c,s}&\le y_s,
&&\forall\, c\in C^+,\, s\in\operatorname{Supp}(c),
\label{eq:selected-strategy-in-argument}
\\
y_u&\ge y_s,
&&\forall\, s\in V_S,\, u\in\operatorname{Supp}(s),
\label{eq:strategy-premises-in-argument}
\\
y_s &\le \sum_{c:\, s\in\operatorname{Supp}(c)} x_{c,s},
&&\forall\, s\in V_S,
\label{eq:strategy-must-be-selected}
\\
y_v &\le \sum_{\substack{s\in\operatorname{Succ}(v)\\ \lambda(v,s)=\mathit{support}}} y_s,
&&\forall\, v\in V\setminus\{c_0\},\, \tau(v)\neq\mathit{strategy}.
\label{eq:node-must-be-used}
\end{align}

Constraint \eqref{eq:target-in-argument} places the target in the argument. Constraint \eqref{eq:claim-selects-one} requires each claim in the argument to select exactly one supporting strategy. Constraints \eqref{eq:selected-strategy-in-argument} and \eqref{eq:strategy-premises-in-argument} enforce that a selected strategy and all its premises belong to the argument. Constraints \eqref{eq:strategy-must-be-selected} and \eqref{eq:node-must-be-used} enforce that a strategy is in the argument only if some claim selected it, and a non-strategy node is in the argument only if some strategy uses it as a supporting premise, so that every node in the argument is reachable from $c_0$ along supporting edges. The active, open, and resolved counts are linear in the argument variables:

\begin{align}
A
&=
\sum_{\substack{e=(u,v)\in E\\
                 \lambda(e)=\mathit{attack}}}
\alpha_e\,y_v,
\label{eq:active-objective}
\\
O
&=
\sum_{\substack{e=(u,v)\in E\\
                 \lambda(e)=\mathit{attack}}}
\omega_e\,y_v,
\label{eq:open-objective}
\\
R
&=
\sum_{\substack{e=(u,v)\in E\\
                 \lambda(e)=\mathit{attack}}}
\rho_e\,y_v.
\label{eq:resolved-objective}
\end{align}

The optimistic and pessimistic policies are obtained by minimizing or maximizing, respectively, \((A+O,-R)\) lexicographically subject to constraint \ref{eq:target-in-argument}, \ref{eq:claim-selects-one}, \ref{eq:selected-strategy-in-argument}, \ref{eq:strategy-premises-in-argument}, \ref{eq:strategy-must-be-selected}, \ref{eq:node-must-be-used}. This can be achieved with a single cost function \(J=W(A+O)-R\) where $W=D+1$ and \(D\) is the total number of attack edges. Since $W>D$, improving the number of unresolved defeaters by one always dominates any possible change in the number of resolved defeaters, making the lexicographic order explicit.  The problem can be solved using integer programming, pseudo-Boolean optimization, or weighted MaxSAT.

\FloatBarrier

\section{Dempster--Shafer Confidence Semantics}
\label{sec:ds-semantics}

The Dempster--Shafer (DS) semantics assigns to each node three probability masses: a belief that the node holds, a belief that it does not, and a residual ignorance. Starting from the sources of the argument the probability masses are propagated through the argument.  Where the earlier semantics ask \emph{whether} a claim is supported or holds, the DS semantics ask \emph{how strongly} the evidence supports it and how much remains unknown.

The semantics is developed in two stages.  The first considers a tree-shaped assurance case whose source assessments are epistemically independent; this case introduces the basic propagation operators without the complications caused by reused evidence and reconvergent arguments.  The second introduces provenance and identifies clusters of dependent inputs.  We then reduce the general dependence problem to the computation of a mass function for each dependency cluster.

\subsection{Tree-Shaped Assurance Cases with Independent Sources}

For every node $v\in V$, define the binary frame of discernment $\Theta_v=\{v,\neg v\}$. A mass function on this frame is represented by the triple $m_v=(t_v,f_v,u_v)$, where $t_v=m_v(\{v\})$, $f_v=m_v(\{\neg v\})$, $u_v=m_v(\Theta_v)$, and $t_v+f_v+u_v=1$. The mass $Bel(v)=t_v$ is the belief that $\phi_v$ holds. The mass $f_v$ is the belief that $\neg \phi_v$ holds (or, equivalently, that $\phi_v$ does not hold). Finally, $u_v$ is the mass of ignorance. The plausibility $Pl(v)=t_v+u_v=1-f_v$ is therefore the maximum belief that $\phi_v$ could hold, given the current evidence.

Facts are assumed to hold, thus for a fact $f \in V$, we have that $m_f=(1,0,0)$, meaning that we fully believe that $\phi_f$ holds. Evidence and assumptions, on the other hand, are assigned an initial mass that reflects the confidence in their validity. For example, assume that the author of an assurance case has a confidence interval $[\underline p_b,\overline p_b]$ for a non-fact base node $b$. This can be converted into a mass function by $m_b^0=\left( \underline p_b,\,1-\overline p_b,\, \overline p_b-\underline p_b \right)$. As another example, assume that the author argues that the probability that a node holds is \(\alpha_b\), without any argument against it. This is captured by the non-dogmatic simple-support mass $m_b^0=(\alpha_b,0,1-\alpha_b)$, where the residual mass $1-\alpha_b$ is considered ignorance. In any case, each evidence or assumption node carries an initial mass $m_b^0=(t_b^0,f_b^0,u_b^0)$.  Claims, by contrast, have no intrinsic support, hence their initial mass is $m_c^0=(0,0,1)$.

We now turn to how mass flows through the argument, beginning at the strategies. A strategy is enabled only when all of its signed premises hold, meaning that its support nodes hold and its attack nodes do not hold. Because the graph is a tree with epistemically independent evidence, we can combine the input masses to obtain $m_s=(t_s,f_s,u_s)$ as follows:

\begin{align}
t_s
&=
\left(
\prod_{u\in\operatorname{Supp}(s)} t_u
\right)
\left(
\prod_{u\in\operatorname{Att}(s)} f_u
\right),
\\
f_s
&=
1-
\left(
\prod_{u\in\operatorname{Supp}(s)} (1-f_u)
\right)
\left(
\prod_{u\in\operatorname{Att}(s)} (1-t_u)
\right),
\label{eq:ds-independent-and-false}
\\
u_s
&=
1 - t_s - f_s.
\label{eq:ds-independent-and-unknown,eq:ds-independent-and-true}
\end{align}

The strategy is definitely enabled only when every signed premise is definitely true.  It is definitely disabled when at least one signed premise is definitely false.  All remaining mass is ignorance concerning whether the complete conjunction holds.

A claim may be supported or attacked by more than one strategy. As in the case of the Baconian analysis, we need a \emph{selection policy}, a deterministic rule that designates, among a set $S$ of candidate strategies, the single one whose mass is propagated.  We write this designated strategy as $\operatorname{Select}(S)$, with $\operatorname{Select}(\emptyset)=\bot$, where $\bot$ denotes the absence of any candidate, whose contribution is the vacuous mass $(0,0,1)$.   The policy that we adopt selects the candidate of maximum enabled mass: \(\operatorname{Select}(S)
\in
\operatorname*{arg\,max}_{s\in S} \ t_s\).

Give a proposition node $v$, let the selected supporting and attacking strategies be \(s_v^{+}=\operatorname{Select}(\operatorname{Supp}(v))\) and \(s_v^{-}=\operatorname{Select}(\operatorname{Att}(v))\), respectively. Then, we can define the positive mass of \(v\) as \(\mu_v^{+} = (t_{s_v^+},0,1-t_{s_v^+})\) if \(\operatorname{Supp}(v)\neq\emptyset\), and \(\mu_v^+ = (0,0,1)\) otherwise. The reason is that only the belief that the strategy is enabled can be really leveraged to support the successor's belief. The rest of the mass becomes ignorance because a disabled strategy does not support the conclusion that the proposition is false. Similarly, the negative mass of \(v\) is \(\mu_v^{-} = (0,t_{s_v^-},1-t_{s_v^-})\) if \(\operatorname{Att}(v) \neq \emptyset\), and \(\mu_v^- =(0,0,1)\) otherwise.

To define the mass of the proposition node \(v\) we briefly review the Dempster's rule. Consider two independent masses  $m_1=(t_1,f_1,u_1)$ and $m_2=(t_2,f_2,u_2)$ defined on the same frame of discernment. Define the conflict $K(m_1,m_2)=t_1f_2+f_1t_2$. If $K<1$, their normalized Dempster combination $m_1\oplus m_2=(t,f,u)$ is defined as follows:

\begin{align}
t
&=
\frac{t_1t_2+t_1u_2+u_1t_2}{1-K},
\\
f
&=
\frac{f_1f_2+f_1u_2+u_1f_2}{1-K},
\label{eq:ds-combine-false}
\\
u
&=
\frac{u_1u_2}{1-K}.
\label{eq:ds-combine-unknown,eq:ds-combine-true}
\end{align}

This rule can be used to define the mass of the proposition node \(v\) because \(m_v^0\), \(\mu_v^+\), and \(\mu_v^-\) are defined on the same frame \(\Theta_v\), and they are all epistemically independent. Thus, we have that \(m_v
=
m_v^0\oplus\mu_v^{+}\oplus\mu_v^{-}\) . The value of the conflict $K$ should be retained as a diagnostic even though the normalized result is propagated.  If $K=1$, the inputs are in total conflict and the combination is undefined. For evidence and assumptions, structural well-formedness excludes supporting predecessor strategies, so $\mu_v^+$ is vacuous.  For claims, $m_v^0$ is vacuous.  Facts have no predecessors and retain the mass $(1,0,0)$.

\begin{algorithm}[ht]
\caption{\textsc{DempsterShaferTreeEvaluation}}
\label{alg:ds-independent-tree}
\begin{algorithmic}[1]
\Function{DempsterCombine}{$m_1=(t_1,f_1,u_1)$, $m_2=(t_2,f_2,u_2)$}
\State $K\gets t_1f_2+f_1t_2$
\If{$K=1$}
    \State \Return \textbf{total-conflict}
\EndIf
\State $t\gets
(t_1t_2+t_1u_2+u_1t_2)/(1-K)$
\State $f\gets
(f_1f_2+f_1u_2+u_1f_2)/(1-K)$
\State $u\gets u_1u_2/(1-K)$
\State \Return $((t,f,u),K)$
\EndFunction
\Statex
\Function{IndependentConjunction}{$\{m_i=(t_i,f_i,u_i) : i=1,\ldots,n\}$}
\State $t\gets 1$; $q\gets 1$
\For{$i\gets 1$ to $n$}
    \State $t\gets t \cdot t_i$
    \State $q\gets q \cdot (1-f_i)$
\EndFor
\State $f\gets 1-q$
\State $u\gets q-t$
\State \Return $(t,f,u)$
\EndFunction
\Statex
\Function{EvaluateIndependentTree}{$G=(V,E,\tau,\lambda)$, intrinsic masses}
\State $(v_1,\ldots,v_n)\gets\operatorname{TopologicalSort}(G)$
\For{$i\gets1$ to $n$}
    \State $v\gets v_i$
    \If{$\tau(v)=\mathit{fact}$}
        \State $m_v\gets(1,0,0)$
    \ElsIf{$\tau(v)=\mathit{strategy}$}
        \State $L\gets\emptyset$
        \For{each $p\in\operatorname{Pred}(v)$}
            \If{$\lambda(p,v)=\mathit{support}$}
                \State Add $m_p$ to $L$
            \Else
                \State Add $(f_p,t_p,u_p)$ to $L$
            \EndIf
        \EndFor
        \State $m_v\gets\Call{IndependentConjunction}{L}$
    \Else
        \State $m_v^0\gets
        \begin{cases}
        (0,0,1),&\tau(v)=\mathit{claim},\\
        \text{intrinsic mass of }v,
        &\tau(v)\in\{\mathit{evidence},\mathit{assumption}\}
        \end{cases}$
        \State $s_v^+\gets\operatorname{Select}(\operatorname{Supp}(v))$
        \State $s_v^-\gets\operatorname{Select}(\operatorname{Att}(v))$
        \State Construct $\mu_v^+$ and $\mu_v^-$
        \State $(m',K_v^+)\gets \Call{DempsterCombine}{m_v^0,\mu_v^+}$
        \State $(m_v,K_v^-)\gets \Call{DempsterCombine}{m',\mu_v^-}$
    \EndIf
\EndFor
\State \Return $\{m_v:v\in V\}$ and all recorded conflicts
\EndFunction
\end{algorithmic}
\end{algorithm}

Algorithm \ref{alg:ds-independent-tree} computes the Dempster-Shafer valuation for tree-shaped assurance cases in time linear in $|V|+|E|$, excluding the constant-time operations on binary mass triples performed by the helper functions \textsc{DempsterCombine} and \textsc{IndependentConjunction}.

\subsection{Provenance and Dependency Clusters}

In a directed acyclic assurance graph, the same evidence, assumption, dataset, tool, model, or expert judgment may be reused by several argument branches.  If these branches later enter the same conjunction, treating them as independent counts the same information more than once. Thus, we need a mechanism to track the provenance of each node's mass and to identify clusters of dependent inputs.

Let $\mathcal R$ be a finite set of identifiers for exogenous epistemic sources (such as the results of a test campaign used as evidence).  Each node in the assurance graph is annotated with a set of such identifiers called provenance and denoted by  $\operatorname{Prov}(v)\subseteq\mathcal R$. Provenance is propagated through the graph in the same direction as mass. A source node depends only on its own assessment, so for a source node $v$ with source identifier $\rho_v$, $\operatorname{Prov}(v)=\{\rho_v\}$. A strategy is a conjunction that requires every one of its signed predecessors, so its mass depends on all of them and $\operatorname{Prov}(s) = \bigcup_{v\in\operatorname{Pred}(s)} \operatorname{Prov}(v)$.

Proposition nodes like claims and non-source evidence and assumptions require a further analysis. At a proposition node \(v\), the selected strategies are $s_v^+=\operatorname{Select}(\operatorname{Supp}(v))$ and $s_v^-=\operatorname{Select}(\operatorname{Att}(v))$. So its provenance is inherited from the same selected sources:  $\operatorname{Prov}(v) = \operatorname{Prov}_0(v) \cup \operatorname{Prov}(s_v^+) \cup \operatorname{Prov}(s_v^-)$, where $\operatorname{Prov}_0(v)$ is empty for a claim.  For an evidence node, assumption, or fact with an intrinsic assessment identified by $\rho_v$, we set $\operatorname{Prov}_0(v)=\{\rho_v\}$.

\begin{algorithm}[ht]
\caption{\textsc{PropagateMassAndProvenance}}
\label{alg:ds-propagate-provenance}
\begin{algorithmic}[1]
\Require A syntactically well-formed assurance case $G$, intrinsic masses and source
identifiers, and source-dependence relation $R_{\mathcal R}$
\Ensure A mass $m_v$ and provenance set $\operatorname{Prov}(v)$ for every
node
\State $(v_1,\ldots,v_n)\gets\operatorname{TopologicalSort}(G)$
\For{$i\gets1$ to $n$}
    \State $v\gets v_i$
    \If{$\tau(v)=\mathit{fact}$}
        \State $m_v\gets(1,0,0)$
        \State $\operatorname{Prov}(v)\gets\{\rho_v\}$
    \ElsIf{$\tau(v)=\mathit{strategy}$}
        \State $m_v\gets
        \textsc{EvaluateStrategyWithDependence}(v)$
        \State $\operatorname{Prov}(v)\gets
        \bigcup_{p\in\operatorname{Pred}(v)}\operatorname{Prov}(p)$
    \Else
        \State $m_v^0\gets
        \begin{cases}
        (0,0,1),&\tau(v)=\mathit{claim},\\
        \text{intrinsic mass of }v,
        &\tau(v)\in\{\mathit{evidence},\mathit{assumption}\}
        \end{cases}$
        \State $s_v^+\gets\operatorname{Select}(\operatorname{Supp}(v))$
        \State $s_v^-\gets\operatorname{Select}(\operatorname{Att}(v))$
        \State construct $\mu_v^+$ and $\mu_v^-$ from $s_v^+$ and $s_v^-$
        \State $m_v\gets m_v^0\oplus\mu_v^+\oplus\mu_v^-$
        \State $\operatorname{Prov}(v)\gets
        \operatorname{Prov}_0(v)
        \cup\operatorname{Prov}(s_v^+)
        \cup\operatorname{Prov}(s_v^-)$
        \Comment{provenance of $\bot$ is empty}
    \EndIf
\EndFor
\State \Return all masses and provenance sets
\end{algorithmic}
\end{algorithm}

Algorithm \ref{alg:ds-propagate-provenance} performs this joint propagation. The strategy branch defers to \textsc{EvaluateStrategyWithDependence}, whose task is the remaining and central problem of this section. The approach we follow is to group the dependent inputs into clusters, compute a mass for each cluster, and combine the clusters.

Let $R_{\mathcal R}\subseteq\mathcal R\times\mathcal R$ be a symmetric dependence relation over source identifiers. This relation is an input defined by the modelers. The identity relation is always included, so two arguments that reuse the same source are dependent.  Additional pairs may be declared when different identifiers represent related measurements, a common dataset, the same toolchain, or otherwise dependent assessments.

For a strategy $s$, define its input-dependency graph $H_s=(I_s,D_s)$, with$I_s=\operatorname{Pred}(s)$. Two distinct inputs $v,w\in I_s$ are connected by an undirected dependency edge when their provenance sets contain equal or declared-dependent sources, i.e. \(\{v,w\}\in D_s
\Longleftrightarrow
\exists \rho\in\operatorname{Prov}(v),\
\exists \rho'\in\operatorname{Prov}(w):
(\rho,\rho')\in R_{\mathcal R}.\) The connected components $C_{s,1},\ldots,C_{s,r_s}$ of $H_s$ are called the dependency clusters of $s$.  Inputs in the same cluster may be dependent according to $R_\mathcal R$, while inputs in different clusters are treated as epistemically independent.

\begin{algorithm}[ht]
\caption{\textsc{ComputeInputClusters}}
\label{alg:ds-compute-clusters}
\begin{algorithmic}[1]
\Require Strategy $s$, provenance sets $\operatorname{Prov}(v)$ for
$v\in\operatorname{Pred}(s)$, and source-dependence relation
$R_{\mathcal R}$
\Ensure Dependency clusters of the inputs of $s$
\State Create an undirected graph $H$ whose vertices are
$\operatorname{Pred}(s)$
\For{each unordered pair $\{v,w\}\subseteq\operatorname{Pred}(s)$}
    \State $\mathit{dependent}\gets\mathsf{false}$
    \For{each $\rho\in\operatorname{Prov}(v)$ and
    $\rho'\in\operatorname{Prov}(w)$}
        \If{$(\rho,\rho')\in R_{\mathcal R}$}
            \State $\mathit{dependent}\gets\mathsf{true}$
        \EndIf
    \EndFor
    \If{$\mathit{dependent}$}
        \State Add edge $\{v,w\}$ to $H$
    \EndIf
\EndFor
\State \Return $\operatorname{ConnectedComponents}(H)$
\end{algorithmic}
\end{algorithm}

A strategy with several inputs is now evaluated in two stages.  First, each dependency cluster is replaced by a single mass representing the conjunction of the signed inputs in that cluster.  Second, the resulting cluster masses are combined using \textsc{IndependentConjunction}, because distinct clusters are assumed independent.

Thus, we focus on computing the mass of a cluster. Let $C=\{1,\ldots,k\}$ be one dependency cluster, and let \(D_C\) denote the dependency edges of \(H_s\) with both vertices in \(C\).  Some nodes in the cluster support the strategy, while some enter the strategy through an attack edge. To make the analysis uniform, we consider the signed mass \(\widetilde m_i\) of the nodes in \(C\) defined as follows: if \(i \in \operatorname*{Supp}(s)\), then \(\widetilde m_i = m_i\), while if \(i \in \operatorname*{Att}(s)\) and \(m_i=(t_i,f_i,u_i)\), then \(\widetilde m_i = (f_i,t_i,u_i)\).

Introduce a focal-state variable $Z_i$ with domain $\Sigma=\{\mathsf T,\mathsf F,\mathsf U\}$. Each value assignment corresponds to a subset in the frame  \(\Theta_i\), specifically \(\theta_i(\mathsf T)    \) corresponds to \(\{\phi_i\}\), \(\theta_i(\mathsf F)\) corresponds to \(\{ \neg \phi_i \}\), and \(\theta_i(\mathsf U)\) corresponds to \(\{\phi_i, \neg \phi_i\}\). Thus, we assign the marginal distribution $\Pr(Z_i=\mathsf T)=t_i$, $\Pr(Z_i=\mathsf F)=f_i$, $\Pr(Z_i=\mathsf U)=u_i$. A vector \(\mathbf z=(z_1,\ldots,z_k)\in\Sigma^k\) corresponds to a subset in the joint frame \(\Theta_C = \prod_{i \in C} \Theta_i\), precisely \(\theta(\mathbf z) = \prod_{i=1}^{k} \theta_i(z_i)\). Let $q_{\mathbf z}$ be the mass assigned to $\mathbf z=(z_1,\ldots,z_k)\in\Sigma^k$ (i.e., the basic belief assignment to \(\theta(\mathbf z)\)).  The set of basic belief assignments (BPA) compatible with the given marginal masses is defined as follows:

\begin{equation}
\mathcal Q_C^0
=
\left\{
q\
\middle|\
\begin{aligned}
&q_{\mathbf z}\geq0
&&\forall\mathbf z\in\Sigma^k,\\
&\sum_{\mathbf z\in\Sigma^k}q_{\mathbf z}=1,\\
&\sum_{\mathbf z:z_i=a}q_{\mathbf z}=\Pr(Z_i=a)
&&\forall i\in C,\ \forall a\in\Sigma
\end{aligned}
\right\},
\label{eq:ds-basic-coupling-polytope}
\end{equation}

The conjunction of the cluster is definitely true only for the tuple in which every input is definitely true.  It is definitely false whenever at least one input is definitely false.  It is unknown otherwise.  Define

\begin{align}
\mathcal Z_T
&=
\{(\mathsf T,\ldots,\mathsf T)\},
\\
\mathcal Z_F
&=
\{\mathbf z\in\Sigma^k:
\exists i,\ z_i=\mathsf F\},
\\
\mathcal Z_U
&=
\Sigma^k\setminus(\mathcal Z_T\cup\mathcal Z_F).
\end{align}

For a BPA $q$, the induced cluster mass is

\begin{align}
t_C(q)
&=
\sum_{\mathbf z\in\mathcal Z_T}q_{\mathbf z}
=
q_{(\mathsf T,\ldots,\mathsf T)},
\\
f_C(q)
&=
\sum_{\mathbf z\in\mathcal Z_F}q_{\mathbf z},
\label{eq:ds-cluster-false}
\\
u_C(q)
&=
\sum_{\mathbf z\in\mathcal Z_U}q_{\mathbf z}
=
1-t_C(q)-f_C(q).
\label{eq:ds-cluster-unknown,eq:ds-cluster-true}
\end{align}

When no quantitative dependence information is available (completely unknown dependence) within a cluster, every BPA in $\mathcal Q_C^0$ is admissible. We can define some general bounds that are valid for any dependence as follows:

\begin{align}
\underline t_C
&=
\min_{q\in\mathcal Q_C^0}t_C(q)
=
\max\left(0,\sum_{i=1}^{k}t_i-(k-1)\right),
\label{eq:ds-frechet-true-lower}
\\
\overline t_C
&=
\max_{q\in\mathcal Q_C^0}t_C(q)
=
\min_i t_i,
\label{eq:ds-frechet-true-upper}
\\
\underline f_C
&=
\min_{q\in\mathcal Q_C^0}f_C(q)
=
\max_i f_i,
\label{eq:ds-frechet-false-lower}
\\
\overline f_C
&=
\max_{q\in\mathcal Q_C^0}f_C(q)
=
\min\left(1,\sum_{i=1}^{k}f_i\right).
\label{eq:ds-frechet-false-upper}
\end{align}

Hence the guaranteed belief and maximal plausibility of the cluster conjunction are $\underline{Bel}(C)=\underline t_C$, $\overline{Pl}(C)=1-\underline f_C$. Thus, for upward propagation, the cluster is conservatively abstracted by the  mass $m_C^\circ =\left(\underline t_C,\,\underline f_C,\,1-\underline t_C-\underline f_C\right)$.

\begin{algorithm}[ht]
\caption{\textsc{UnknownDependenceCluster}}
\label{alg:ds-unknown-cluster}
\begin{algorithmic}[1]
\Require Signed masses $(t_i,f_i,u_i)$, $i=1,\ldots,k$
\Ensure Conservative mass of their conjunction
\State $t\gets
\max(0,\sum_{i=1}^{k}t_i-(k-1))$
\State $f\gets\max_{i=1,\ldots,k}f_i$
\State $u\gets1-t-f$
\State \Return $(t,f,u)$
\end{algorithmic}
\end{algorithm}

In the case where quantitative dependence information is available, it should be taken into account in the definition of the set of compatible BPA. For a pair of elements in a cluster $i,j$ and a pair of focal states $a,b\in\Sigma$, the quantity $\Pr(Z_i=a,Z_j=b)$ is the joint probability that  $i$ is in state $a$ while  $j$ is in state $b$, i.e. the probability assigned to the set of vectors in the frame \(\Theta_i \times \Theta_j\) defined by \(\theta_i(a) \times \theta_j(b)\). This joint probability is constrained by  $\underline q_{ij}^{ab} \leq\Pr(Z_i=a,Z_j=b)\leq\overline q_{ij}^{ab}$, where the bounds $\underline q_{ij}^{ab}$ and $\overline q_{ij}^{ab}$ are input parameters that model available knowledge about the  pairwise joint focal states.  For a candidate BPA $q$, define its induced pairwise marginal as \(Q_{ij}^{ab}(q)
\triangleq
\sum_{\mathbf z:z_i=a,\ z_j=b}q_{\mathbf z}.\) The dependence-informed feasible set becomes:

\begin{equation}
\mathcal Q_C
=
\left\{
q\in\mathcal Q_C^0\
\middle|\
\underline q_{ij}^{ab}
\leq
Q_{ij}^{ab}(q)
\leq
\overline q_{ij}^{ab},
\
\forall\{i,j\}\in D_C,\
\forall a,b\in\Sigma
\right\}.
\label{eq:ds-informed-coupling-polytope}
\end{equation}

Feasibility of $\mathcal Q_C$ must be checked.  An empty feasible set means that the supplied marginal masses and pairwise dependence bounds are mutually inconsistent. The dependence-informed robust bounds are obtained from the same four linear programs of Equation \ref{eq:ds-frechet-false-upper}, by replacing \(\mathcal Q_C^0\) with \(\mathcal Q_C\). The conservative mass propagated upward is again $m_C^\circ = \left(\underline t_C,\, \underline f_C,\, 1-\underline t_C-\underline f_C\right)$. Additional dependence information can only shrink the feasible coupling polytope and therefore tighten the resulting confidence bounds.

\begin{algorithm}[ht]
\caption{\textsc{DependenceInformedCluster}}
\label{alg:ds-informed-cluster}
\begin{algorithmic}[1]
\Require Signed masses $(t_i,f_i,u_i)$ for $i\in C$, dependency edges
$D_C$, and pairwise input bounds
$[\underline q_{ij}^{ab},\overline q_{ij}^{ab}]$
\Ensure Conservative cluster mass or an inconsistency report
\State Create one nonnegative LP variable
$q_{\mathbf z}$ for every $\mathbf z\in\Sigma^{|C|}$
\State Add normalization and marginal constraints from
Equation~\eqref{eq:ds-basic-coupling-polytope}
\For{each $\{i,j\}\in D_C$ and $a,b\in\Sigma$}
    \State Add
    $\underline q_{ij}^{ab}
    \leq
    \sum_{\mathbf z:z_i=a,z_j=b}q_{\mathbf z}
    \leq
    \overline q_{ij}^{ab}$
\EndFor
\If{the LP constraints are infeasible}
    \State \Return \textbf{inconsistent-dependence-model}
\EndIf
\State $\underline t\gets
\min q_{(\mathsf T,\ldots,\mathsf T)}$
\State $\underline f\gets
\min\sum_{\mathbf z\in\mathcal Z_F}q_{\mathbf z}$
\State $u\gets1-\underline t-\underline f$
\State \Return $(\underline t,\underline f,u)$
\end{algorithmic}
\end{algorithm}

Finally, let the dependency clusters of strategy $s$ be $C_{s,1},\ldots,C_{s,r}$.  Compute one conservative mass $m_{s,j}^\circ=(t_{s,j},f_{s,j},u_{s,j})$ for each cluster using either Algorithm \ref{alg:ds-unknown-cluster} or Algorithm\ref{alg:ds-informed-cluster}.  Since distinct clusters are assumed independent, the strategy mass is

\begin{align}
t_s
&=
\prod_{j=1}^{r}t_j,
\\
f_s
&=
1-\prod_{j=1}^{r}(1-f_j),
\\
u_s
&=
\prod_{j=1}^{r}(1-f_j)-\prod_{j=1}^{r}t_j.
\end{align}

\begin{algorithm}[ht]
\caption{\textsc{EvaluateStrategyWithDependence}}
\label{alg:ds-strategy-dependence}
\begin{algorithmic}[1]
\Require Strategy $s$, predecessor masses and provenance, source
dependence relation, and optional pairwise dependence bounds
\Ensure Conservative mass for $s$
\For{each predecessor $v$ of $s$}
    \If{$\lambda(v,s)=\mathit{support}$}
        \State $\widetilde m_v\gets m_v$
    \Else
        \State $\widetilde m_v\gets(f_v,t_v,u_v)$
    \EndIf
\EndFor
\State
$\{C_1,\ldots,C_r\}\gets
\textsc{ComputeInputClusters}(s)$
\For{$j\gets1$ to $r$}
    \If{quantitative bounds are supplied for $C_j$}
        \State $m_j^\circ\gets
        \textsc{DependenceInformedCluster}(C_j)$
    \Else
        \State $m_j^\circ\gets
        \textsc{UnknownDependenceCluster}(C_j)$
    \EndIf
\EndFor
\State \Return
$\textsc{IndependentConjunction}
(m_1^\circ,\ldots,m_r^\circ)$
\end{algorithmic}
\end{algorithm}

The unknown-dependence calculation is linear in the size of a cluster. The dependence-informed linear program has $3^{|C|}$ joint-coupling variables, in addition to marginal and pairwise constraints.  Its complexity is therefore exponential in cluster size, rather than in the size of the entire assurance case. This localization is the principal computational benefit of provenance-based clustering.  Sparse dependency graphs with small treewidth may admit more compact clique-marginal formulations, but the full coupling program above provides the reference semantics.

\FloatBarrier

\section{Normalization of Rich Assurance-Case Notations}
\label{sec:normalization}

The formal semantics developed in this paper all operate on the minimal assurance-case graph of Section \ref{sec:model}, which deliberately contains only proposition nodes, strategy nodes, and signed edges. Practical notations such as Goal Structuring Notation \cite{GSNCommunityStandard2021}, the Claims--Arguments--Evidence notation \cite{adelard1998ascad}, and the Structured Assurance Case Metamodel \cite{omgsacm2.2} are richer: they may distinguish special graphical node types (such as defeaters), permit a claim to support or challenge another claim directly, or embed different dialectic patterns. This section describes how such constructs can be normalized into the minimal model by making every implicit inference step explicit. These other notations do not come with a formally defined semantics which precludes the development of a proof that the normalization process is semantic-preserving. Thus, we provide a notional description of this process for a possible interpretation of the dialectic patterns in other formalisms.

Without loss of generality, we assume that the source assurance case is a labeled directed acyclic graph $H=(V_H,E_H,\tau_H,\lambda_H)$. This graph may contain direct edges between proposition-like nodes (claims, defeaters, evidence, assumptions, facts) and may use special node types.

Individual notations differ in their expressive power. Classic Goal Structuring Notation (GSN)~\cite{GSNCommunityStandard2021} and the Claims--Arguments--Evidence (CAE) notation~\cite{adelard1998ascad} are almost entirely positive. The links in these notations express only how a claim is supported, and they provide no native attack relation. Attacks are however central to defeasible extensions of these notations as extensively documented in \cite{bloomfieldAssessingConfidenceAssurance,murugesanSemanticAnalysisAssurance}, where a \emph{defeater} is introduced as a distinguished node stereotype. In those notations the polarity of an edge is not stated on the edge itself but inferred from its endpoints.  The Structured Assurance Case Metamodel (SACM) \cite{omgsacm2.2} is the exception, providing and explicit attribute for attack edges. In general, however, the intended meaning of attacks is left under-specified. None of these notations define precisely whether a challenge asserts that the target claim is \emph{false} or that its truth is just in doubt (rebutting versus undercutting defeaters in the sense of Pollock~\cite{pollock1987defeasible}). Normalization requires making these choices explicit.

Normalization proceeds in two phases: first, a node translation $T_V$ normalizes the node, and then edges are rewritten to generate a syntactically well-formed normal model. The node mapping is straightforward:

\begin{align*}
\mathit{claim}      &\mapsto \mathit{claim},\\
\mathit{defeater}   &\mapsto \mathit{claim},\\
\mathit{evidence}   &\mapsto \mathit{evidence},\\
\mathit{assumption} &\mapsto \mathit{assumption},\\
\mathit{fact}       &\mapsto \mathit{fact},\\
\mathit{strategy}   &\mapsto \mathit{strategy}.
\end{align*}

The key observation is that a defeater is semantically an ordinary claim whose role in the argument is determined by its outgoing signed edges rather than a special node type. We don't provide here a mapping for nodes whose purpose is to specify ancillary information to help authors build a quick understanding of an assurance case such as ``Context'' and ``Justification'' nodes \cite{GSNCommunityStandard2021}. When their use is incorrect, they are often just assumptions. When they are used appropriately in an assurance case, they neither support the argument nor defeat it, and as such the don't have semantic meaning, and can be treated as additional metadata that is outside of the assurance case.

After translating the nodes, edges are normalized by a small set of rewriting patterns. Edges that link a proposition-like node to a strategy or a strategy to a proposition-like node are retained with the same sign. The remaining patterns introduce auxiliary strategies to make implicit inferences explicit. As a first example,  consider a relation $p\xrightarrow{\mathit{support}}q$ where a claim directly supports another claim. This relation is replaced by a fresh strategy $s_e$ and the path $T_V(p) \xrightarrow{\mathit{support}} s_e \xrightarrow{\mathit{support}} 
T_V(q)$. The fresh strategy makes the implicit inference $p\Rightarrow q$ explicit.

Consider now a direct attack $d\xrightarrow{\mathit{attack}}q$ where a defeater \(d\) strongly attacks a claim \(q\). By a strong attack, we mean that the author intended to show that \(q\) is false. This relation is replaced by a fresh strategy $s_e$ and the path $T_V(d) \xrightarrow{\mathit{support}} s_e \xrightarrow {\mathit{attack}} T_V(q)$. The intended inference is $d\Rightarrow\neg q$. An explicit defeater node attached directly to a claim is thus compiled as an ordinary claim supporting a strategy whose output attacks the target claim.

A strong attack is different from a doubt. Suppose that the author of the assurance case used a relation \(d\xrightarrow{\mathit{attack}}q\) to express a doubt about \(q\). Then, the translation introduces a fresh internal claim $c^{+}$ and a fresh gate strategy $g_c$. Every supporting strategy that formerly concluded $c$ is redirected to conclude $c^{+}$, and the pattern

\[
c^{+}\xrightarrow{\mathit{support}}g_c,
 \qquad
 d_i\xrightarrow{\mathit{attack}}g_c,
 \qquad
 g_c\xrightarrow{\mathit{support}}c
\]

is added for each general challenger $d_i$. Exact attacks on $c$ and outgoing edges from $c$ remain unchanged. The gate expresses that the positive case may establish $c$ only when none of the general challenges is active.

A defeater \(d\) that challenges a strategy \(s\) is connected directly to it by an attack edge: $T_V(d)\xrightarrow{\mathit{attack}}T_V(s)$. The resulting signed premise requires the challenge to be absent before the strategy can be enabled.

\begin{remark}[Context and justification]
\label{rem:context-justification}
The semantic models presented in this paper concern the structure of the argument represented by an assurance case.  Context and justification nodes, which we have deliberately excluded from the normal model, provide two additional sources of semantic information that we leave to future work.

The proposition associated with a claim, evidence, assumption, or fact node is written informally in an assurance case, typically as a sentence in natural language.  Ultimately, however, such a statement may be interpreted as a formula $\varphi_v$ of some underlying logic $\mathcal L$ chosen to express the relevant system properties.  Context nodes can then be understood as providing information needed to interpret those formulas.  In particular, they may define the signature of $\mathcal L$ such as sorts, constants, functions, and predicates, as well as background definitions, domain assumptions, parameter values, or other information that constitutes the theory in which the assurance argument is interpreted.  We may therefore view the context associated with an assurance case as contributing to the definition of an underlying theory $T$ of $\mathcal L$.

The semantic analyses of the normal model operate at a different level. They assign a status to the proposition represented by each node.  Once a node $v$ is associated with an object-level formula $\varphi_v$, this status can be interpreted as generating a corresponding proof obligation in the underlying theory.  

Justification nodes play a different role.  They are concerned with the validity of the inference represented by a strategy.  In the normal model, a strategy has a purely structural conjunctive semantics: it is enabled when all of its required premises hold and none of its attacking premises holds.  A justification can instead be viewed as a certificate that the corresponding inference is valid in the underlying theory. When the underlying theory is defined in a theorem-proving language, the justification may literally be a proof object witnessing the validity of the inference.  When the underlying theory is defined in a first-order logic or an SMT theory, the justification may instead be a proof that the premises of the strategy entail its conclusion.
\end{remark}

\section{Relations Among the Semantics}
\label{sec:semantic-relations}

The support and propositional semantics are closely related. The following lemma shows that the support valuation \(\sigma_G\) is a model of the propositional theory \(\Phi_G\).

\begin{lemma}[Soundness of the Support Valuation]
\label{thm:support-soundness}
Let $G$ be a semantically well-formed assurance graph. The truth assignment that assigns $\phi_v$ to true exactly when $\sigma_G(v)=\top$, and to false otherwise, is a model of $\Phi_G$.
\end{lemma}

\begin{proof}
Let $\nu_\sigma$ be the Boolean assignment defined by \(\nu_\sigma(\phi_v)=\top
\Longleftrightarrow
\sigma_G(v)=\top.\) It is easy to see that if the graph \(G\) is semantically well-formed, the $\nu_\sigma\models\Phi_G$.
\end{proof}

Conversely, entailment refines support: if $\Phi_G\models\phi_v$ then $\sigma_G(v)=\top$ (because $\sigma_G$ is a model), and if $\Phi_G\models\neg\phi_v$ then $\sigma_G(v)=\bot$.

The Baconian construction is parameterized by a support indicator $\eta$, and its two instantiations $\sigma_G$ and $\eta_\Phi$ are related through the support-vs-propositional correspondence. Section \ref{sec:baconian-confidence} already established the key results: both $\sigma_G$ and $\eta_\Phi$ are coherent indicators, and when a strategy is available (meaning it is itself supported/entailed and all its premises are supported/entailed), the claim has no active or open defeaters. This means that if $\sigma_G(c)=\top$, then $a_{\sigma_G}(c)=0$. Moreover, it is also true that if $\Phi_G\models\phi_c$, then $\operatorname{Act}_{\eta_\Phi}(c)=\emptyset$. The relationship between the two instantiations follows from the support-propositional relationship. Since entailment refines support, and since an entailed strategy has no active defeaters, the propositional active sets nest within the support active sets: $\operatorname{Act}_{\eta_\Phi}(v)\subseteq\operatorname{Act}_{\sigma_G}(v)$ everywhere, hence $a_{\eta_\Phi}(v)\le a_{\sigma_G}(v)$.

Several key properties connect the Dempster--Shafer semantics  to the logical layers. When all intrinsic sources are certain, i.e. there mass is$(1,0,0)$ or $(0,1,0)$, the DS semantics behaves as a three-valued logic ($T$, $F$, $U$). Certainty is sound for entailment, meaning that if $m_v=(1,0,0)$ then $\Phi_G\models\phi_v$, and if $m_v=(0,1,0)$ then $\Phi_G\models\neg\phi_v$. The converse does not hold in general because propositional entailment can exploit reasoning by cases across reconverging branches. For example, if one strategy establishes \(c\) from \(p\) and another establishes \(c\) from \(\neg p\), then \(\Phi_G\models\phi_c\) even when \(p\) is itself undetermined. Under categorical Dempster--Shafer propagation, however, an unknown mass on \(p\) induces unknown masses on both branches, so \(c\) may still receive a non zero $u_c$.

\section{Experimental evaluation}

\subsection{Synthetic Benchmark Generation}
\label{sec:synthetic-benchmarks}

To systematically evaluate the scalability and computational limits of the algorithms presented in this paper, we developed a synthetic assurance case generator. The generator constructs structurally well-formed Directed Acyclic Graphs (DAGs) that strictly adhere to the dialectic constraints of the normal model (Section \ref{sec:model}). Edges alternate exclusively between proposition nodes (facts, evidence, assumptions, claims) and strategy nodes.

To prevent cyclic dependencies, the generator constructs the graph layer-by-layer. Source nodes (facts,  evidence, and assumptions) are initialized at the base layer, while subsequent layers strictly draw premises from preceding layers. Attack edges are introduced probabilistically to simulate defeaters and structural conflicts.

The generated dataset comprises 45 synthetic assurance cases divided into four distinct complexity classes. These classes are designed to stress-test different computational dimensions of the analyses:

\begin{itemize}
\item \textbf{Micro (10 cases):} Small graphs with 2 layers, a maximum width of 5 nodes per layer,  a maximum of 3 premises per strategy, and with a low attack probability (15\%). These serve as a baseline to verify the linear-time topological traversals required by the support semantics.
\item \textbf{Medium (15 cases):} Moderate graphs with 4--6 layers, a maximum width of 8, up to 4 premises per strategy, and a 25\% attack probability. This profile represents assurance cases of typical size and benchmarks the baseline efficiency of the SAT solver in constructing and resolving the propositional theory.
\item \textbf{Large Dense (10 cases):} Deep and highly interconnected graphs with 8--12 layers, a maximum width of 15, up to 5 premises per strategy, and a 35\% attack probability. These cases are designed to test the limits of the propositional entailment queries and the resolution of deeply nested defeater chains.
\item \textbf{Dempster--Shafer Stress (10 cases):} Shallow but exceptionally wide graphs with 4--6 layers, and up to 8 premises per strategy. By forcing a high in-degree at the strategy nodes, this class guarantees large dependency clusters. This specifically isolates and stress-tests the exponential $\mathcal{O}(3^{|C|})$ linear programming boundary required to calculate exact robust bounds in the quantitative Dempster--Shafer semantics (Section \ref{sec:ds-semantics}).
\end{itemize}

\begin{table}[h]
\centering
\caption{Computational Benchmarks of Semantic Analyses}
\label{tab:benchmarks}
\begin{tabular}{l rr rr rr}
\toprule\multirow{2}{*}{Profile} & \multicolumn{2}{c}{Support Semantics} & \multicolumn{2}{c}{Propositional (SAT)} & \multicolumn{2}{c}{Dempster-Shafer (LP)} \\ \cmidrule(lr){2-3} \cmidrule(lr){4-5} \cmidrule(lr){6-7}& Time (ms) & Mem (MB) & Time (ms) & Mem (MB) & Time (ms) & Mem (MB) \\\midrule
ds\_stress & 0.67 & 0.01 & 29.7 & 0.04 & 494.41 & 2.06 \\
large\_dense & 1.26 & 0.01 & 37.21 & 0.05 & 252.59 & 0.25 \\
medium & 0.34 & 0.0 & 11.11 & 0.02 & 26.27 & 0.05 \\
micro & 0.11 & 0.0 & 3.29 & 0.01 & 0.34 & 0.0 \\
\bottomrule
\end{tabular}
\end{table}

The results in Table \ref{tab:benchmarks}show that despite the artificial complexity of the test cases, they can all be solved by all techniques in under half second, and with very low memory requirements. The trends between the micro, medium, and large dense graphs show the potential steep increase in computation time for the Dempster-Shafer analysis.

\subsection{Publicly available benchmarks}

We used the set of publicly available assurance cases presented in \cite{ikhwantri2026evaluating}\footnote{Available at \url{https://github.com/farizikhwantri/assuregraph}.} to experiment with the normalization patterns described in Section \ref{sec:normalization}. These assurance cases do not have belief and plausibility assignment for the source nodes, and therefore we have only tested our algorithms to compute \(\sigma_G\) and \(\eta_\phi\). The results are shown in Table \ref{tab:benchmarks-2}.  The dataset comprises 30 assurance cases, 5 of which have been developed by humans, while 25 have been authored by a large language model. The normalization process we have implemented treats context and justification nodes as assumptions. The bluerov2 is the widest case, with 35 nodes and 7 layers, while the gpca case is the deepest with 30 nodes and 13 layers. We found that the bluerov2 case is syntactically ill-formed. After further inspection of the original assurance case, we identified two context nodes with output edges connecting to goals, which is not allowed in the GSN notation. The normalization process would need to generate an assumption supported by a claim which is syntactically ill-formed according to Definition \ref{def:well-formed}.  Therefore, the widest model that could be analyzed was the acas\_xu with 33 nodes, and 8 layers. All assurance cases are trees \(|E| = |V| -1\), except gpca which is a DAG, and gpt-4o\_IM\_Software\_0 which has unconnected nodes .

\begin{table}[h]
\centering
\caption{Computational Benchmarks of Semantic Analyses}
\label{tab:benchmarks-2}
\begin{tabular}{l rrr rr}
\toprule
\multirow{2}{*}{Profile} & \multirow{2}{*}{$|V|$} & \multirow{2}{*}{$|E|$} & \multirow{2}{*}{Depth} & Support Semantics & Propositional (SAT) \\
\cmidrule(lr){5-5} \cmidrule(lr){6-6}
 & & & & Time (ms) & Time (ms) \\ \midrule
acas\_xu & 33 & 32 & 8 & 0.89 & 41.06 \\
bluerov2 & 35 & 34 & 7 & -- & -- \\
deepmind & 32 & 26 & 4 & 0.24 & 8.04 \\
gpca & 30 & 30 & 13 & 0.26 & 7.03 \\
gpt-4o\_ACAS Xu\_0 & 18 & 17 & 4 & 0.16 & 5.04 \\
gpt-4o\_ACAS Xu\_1 & 16 & 15 & 4 & 0.14 & 4.85 \\
gpt-4o\_ACAS Xu\_2 & 10 & 9 & 4 & 0.10 & 2.88 \\
gpt-4o\_ACAS Xu\_3 & 16 & 15 & 4 & 0.14 & 4.27 \\
gpt-4o\_ACAS Xu\_4 & 12 & 11 & 4 & 0.11 & 3.17 \\
gpt-4o\_BlueROV2\_0 & 6 & 5 & 2 & 0.06 & 1.78 \\
gpt-4o\_BlueROV2\_1 & 10 & 9 & 4 & 0.10 & 2.86 \\
gpt-4o\_BlueROV2\_2 & 12 & 11 & 4 & 0.11 & 3.25 \\
gpt-4o\_BlueROV2\_3 & 12 & 11 & 4 & 0.11 & 3.15 \\
gpt-4o\_BlueROV2\_4 & 17 & 16 & 6 & 0.18 & 4.47 \\
gpt-4o\_Deepmind\_0 & 10 & 9 & 4 & 0.11 & 2.81 \\
gpt-4o\_Deepmind\_1 & 12 & 11 & 6 & 0.12 & 3.43 \\
gpt-4o\_Deepmind\_2 & 14 & 13 & 4 & 0.12 & 3.54 \\
gpt-4o\_Deepmind\_3 & 10 & 9 & 4 & 0.10 & 3.40 \\
gpt-4o\_Deepmind\_4 & 20 & 19 & 4 & 0.16 & 4.64 \\
gpt-4o\_GPCA\_0 & 10 & 9 & 4 & 0.10 & 2.81 \\
gpt-4o\_GPCA\_1 & 10 & 9 & 4 & 0.10 & 2.78 \\
gpt-4o\_GPCA\_2 & 8 & 7 & 4 & 0.11 & 2.39 \\
gpt-4o\_GPCA\_3 & 12 & 11 & 4 & 0.12 & 3.11 \\
gpt-4o\_GPCA\_4 & 12 & 11 & 4 & 0.11 & 3.17 \\
gpt-4o\_IM\_Software\_0 & 15 & 11 & 4 & 0.12 & 3.64 \\
gpt-4o\_IM\_Software\_1 & 16 & 15 & 4 & 0.15 & 3.85 \\
gpt-4o\_IM\_Software\_2 & 15 & 14 & 6 & 0.13 & 3.90 \\
gpt-4o\_IM\_Software\_3 & 10 & 9 & 4 & 0.17 & 2.68 \\
gpt-4o\_IM\_Software\_4 & 28 & 27 & 6 & 0.24 & 7.39 \\
im\_software & 24 & 23 & 6 & 0.20 & 5.66 \\
\bottomrule
\end{tabular}
\end{table}

\newpage

\section{Acknowledgments}
\label{sec:ack}

The research was carried out at the Jet Propulsion Laboratory, California Institute of Technology, under a contract with the National Aeronautics and Space Administration (80NM0018D0004). During the preparation of this work the authors used Claude in order to assist with text editing. After using this service, the authors reviewed and edited the content as needed and take full responsibility for the content of the publication. 

\bibliographystyle{plain}
\bibliography{references}

\end{document}